\documentclass[aps,prb,reprint,superscriptaddress,floatfix]{revtex4-2}
\usepackage{graphicx,amsmath,amssymb,bm}
\begin{document}
\title{Quality factor needed for coupled-cavity lattices in merged moir\'e photonic crystals}
\author{Katsunori Wakabayashi}
\affiliation{Research Center for Materials Nanoarchitectonics (MANA), National Institute for Materials Science (NIMS), Namiki 1-1, Tsukuba 305-0044, Japan}
\affiliation{School of Science and Technology, Kwansei Gakuin University, Gakuen-Uegahara 1, Sanda 669-1330, Japan}
\affiliation{Center for Spintronics Research Network (CSRN), The University of Osaka, Toyonaka 560-8531, Japan}
\author{Yuji Hamai}
\affiliation{School of Science and Technology, Kwansei Gakuin University, Gakuen-Uegahara 1, Sanda 669-1330, Japan}
\date{November 28, 2026}
\begin{abstract}
Merged moir\'e photonic crystals are single dielectric layers patterned with two rotated lattices of holes. Experiments have demonstrated lasing from their flat-band modes, which are localized at the centers of the moir\'e cell. We construct maximally localized Wannier functions of a pair of flat bands from the calculated fields and obtain a Slater--Koster model of $p_x$ and $p_y$ orbitals on the triangular moir\'e lattice, also where a dispersive band crosses the pair. The hopping $t$ between neighboring centers decreases exponentially with the moir\'e period $L_{\rm M}$. With a loss that is independent and equal at every center, light spreads from one center over about $(Q/Q_{\rm min})L_{\rm M}$ before it is lost, where $Q$ is the quality factor, $Q_{\rm min}=f/2t$, and $f$ is the frequency, and full-wave calculations started from one Wannier function follow the model. The quality factor $Q_{\rm min}$ thus gives the scale of a lattice of coupled cavities, and $Q_{\rm min}$ increases exponentially as the twist angle decreases. In slabs of silicon and indium gallium arsenide phosphide, with the radiation approximated by such a loss, the radiative $Q$ of the periodic structure is estimated to exceed $Q_{\rm min}$ above about $5^\circ$. Quality factors of about $10^3$, measured below threshold, lie below $Q_{\rm min}$ at $2.65^\circ$ and $6^\circ$. A change of the radii of the holes around one center by about $0.2a/Q_{\rm min}$, where $a$ is the lattice constant, detunes that center from its neighbors by $t$. Predictions of the hopping at three smaller angles, recorded before the calculations, agree with them to within 2\%, and at one of these angles we changed the method after a first result. Bandwidths calculated for nanolaser arrays follow an exponential law of this form from $9.43^\circ$ down to $2^\circ$.
\end{abstract}
\maketitle

\section{Introduction}
Photonic moir\'e crystals are used in experiments as lattices of cavities localized at the centers of the moir\'e cell. A membrane of indium gallium arsenide phosphide (InGaAsP) patterned with two rotated triangular lattices of holes lases at $2.65^\circ$ from two degenerate flat bands of $p_x$ and $p_y$ modes~\cite{Mao2021}, and arrays of such nanolasers lase with synchronized phases at $9.43^\circ$~\cite{Luan2023}. In these membranes the two rotated lattices of holes share a single layer, a structure called a merged moir\'e photonic crystal, and such a layer of gallium nitride (GaN) lases from flat bands at $6^\circ$~\cite{Raun2023}. A silicon slab with two rotated lattices of holes at $2.6^\circ$ serves as a nanocavity for harmonic generation~\cite{Ji2025}. Moir\'e patterns flatten the electronic bands of twisted bilayer graphene~\cite{Bistritzer2011,Cao2018,Andrei2020,Sato2021}, and in photonics they localize light~\cite{Wang2020,Oudich2024,Tang2026,Lavignac2026}, flatten the bands of twisted bilayer photonic crystals~\cite{Dong2021,Tang2021}, and control the scattering of light by twisted bilayer slabs~\cite{Lou2021}. Calculations of twisted bilayer slabs also show quasibound states in the continuum~\cite{Huang2022}, and a moir\'e bilayer cavity has been made of hexagonal boron nitride~\cite{Spencer2025}. Flat bands are realized in many other artificial lattices~\cite{Leykam2018}.

\begin{figure*}
\includegraphics[width=\textwidth]{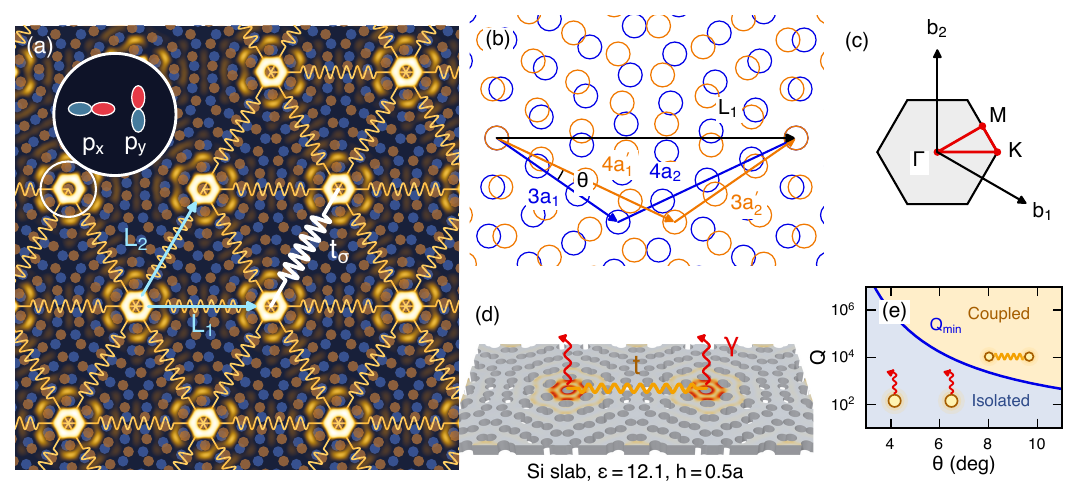}
\caption{Merged moir\'e structure for $(m,n)=(3,4)$, $\theta=9.43^\circ$, and $r=0.2424a$. (a) Top view with the dielectric (dark blue) and the holes of the first (blue) and second (brown) lattices. The color shows $|H_z|^2$ of the flat pair for $\varepsilon=6.25$, summed over the two modes at M, from zero (no color) through orange to its maximum (white). The pair is localized at the moir\'e centers (AA), where holes of the two lattices coincide. The springs are a schematic of the coupling and connect the centers into a triangular lattice with the vectors $\bm L_1$ and $\bm L_2$, and the white spring marks the $\sigma$ hopping $t_\sigma$. The magnified circle is a schematic of the $p_x$ and $p_y$ orbitals at one center. (b) The vector $\bm L_1=3\bm a_1+4\bm a_2=4\bm a_1'+3\bm a_2'$ in the primitive vectors of both lattices, with the angle $\theta$ (arc). (c) Brillouin zone of the moir\'e lattice with $\bm b_i\cdot\bm L_j=2\pi\delta_{ij}$ and the path $\Gamma$--M--K--$\Gamma$ (red). (d) Silicon slab of Sec.~\ref{sec:slab} in air, with thickness $h$. The color on the top face shows the electric energy density of the flat pair in the mid-plane, summed over the two modes at $\Gamma$, relative to its maximum. The spring $t$ and the wavy arrows $\gamma$ are a schematic of the coupling and of the radiation. (e) $Q_{\rm min}=f/2t$ in the silicon slab (line). With a loss equal at every center, light spreads over about $(Q/Q_{\rm min})L_{\rm M}$. Well above the line light moves from center to center before it is lost, and well below it each center radiates as an isolated cavity (schematics).}
\label{fig:structure}
\end{figure*}

Weakly coupled cavities guide light in coupled-resonator optical waveguides~\cite{Yariv1999}, and tight-binding models describe coupled defect modes of photonic crystals~\cite{Stefanou1998,Bayindir2000}. Topological photonic crystals have localized corner states~\cite{Phan2021,Phan2024OE}, and such a state serves as a nanocavity~\cite{Ota2019}. A moir\'e crystal acts as such a lattice of coupled cavities when light excited at one center reaches other centers before it is lost. We measure this regime by the ratio $Q/Q_{\rm min}$ of the quality factor $Q$ to $Q_{\rm min}=f/2t$, where $f$ is the frequency and $t$ the coupling between neighboring centers (Sec.~\ref{sec:slab}). The ratio gives a scale and not a sharp threshold. The long moir\'e period folds the light line to low frequencies, and the localized modes radiate as guided resonances of the slab~\cite{Johnson1999,Fan2002}. As the twist angle decreases, $t$ decreases with the growing distance between the centers, and $Q_{\rm min}$ increases. The experiments with lasers relate to this passive measure only in part, because the lasing also depends on the pump, the gain, and the detuning of the centers. Lasers at $2.65^\circ$, $4.41^\circ$, $6.01^\circ$, and $9.43^\circ$ lase from a single unit cell~\cite{Mao2021}, while arrays at $9.43^\circ$ lase with synchronized phases, and the synchronized lasing at smaller angles is more sensitive to fabrication defects~\cite{Luan2023}. In moir\'e cavities with a lattice mismatch the quality factor increases above that of an isolated cell as the cell becomes smaller, and the resonances repeat over the cells at a mismatch of 102~nm but not in the larger cells at 60~nm~\cite{Kim2026}. In contrast, in a monolayer moir\'e superlattice with perturbed lattice sites the calculated quality factor of the moir\'e resonance increases with the size of the supercell~\cite{LiW2026}. The quality factor measured below threshold in Ref.~\onlinecite{Mao2021} at $2.65^\circ$ is about 940, more than four orders of magnitude below $Q_{\rm min}$ given by the bandwidth calculated for that structure (Sec.~\ref{sec:exp}).

A design of these structures requires the coupling as a function of the twist angle, and the cost of a full-wave calculation grows with the area of the moir\'e cell. The effective models of moir\'e photonic crystals that we know of treat two layers or one dimension. One-dimensional bilayers have been described by a single-band tight-binding model~\cite{Nguyen2022} and by a model on the scale of the unit cell~\cite{Trushin2026}. In twisted bilayers the localized states have been described by $s$ and $p_{x,y}$ levels in an effective potential well~\cite{Wang2022}, by hopping matrices between dielectric resonators~\cite{Yi2022}, and by the Fourier transforms of single-layer Wannier functions~\cite{Xu2025}. In a merged structure the two lattices share one layer, and a model of the orbitals at the moir\'e centers, with hoppings derived from the calculated fields, remains to be constructed.

Maximally localized Wannier functions~\cite{Marzari1997,Marzari2012} give such a model, with hoppings that follow from the calculated fields with no fit to the bands. For the flat bands of twisted bilayer graphene they give models on a honeycomb lattice~\cite{Koshino2018,Kang2018}. The centers of the Wannier functions, given by the Zak phase or the Wilson loop, characterize topological lattices~\cite{Liu2017} and photonic crystals~\cite{Liu2018,BlancoDePaz2019,Phan2024}. Wannier functions of photonic crystals have been constructed~\cite{Busch2003,Whittaker2003,Stollenwerk2011,Wolff2013,Hamai2023}, and earlier tight-binding models of photonic crystals fitted the hoppings to the bands~\cite{Lidorikis1998}. Two features of the moir\'e crystal make the construction difficult. Photonic crystals have no natural atomic orbitals that could serve as starting functions~\cite{Takeda2006}, and in a large moir\'e cell the flat bands cross dispersive bands, and one band index follows different modes at different wave vectors. We start the construction from the transport gauge of the discrete adiabatic transport~\cite{Hamai2026} and from the selected columns of the density matrix (SCDM)~\cite{Damle2015}, which both need no starting orbitals. At each wave vector we keep the two modes whose fields occupy the smallest area. Unlike a fit to the levels at a few wave vectors, the Wannier functions give the hopping matrix to each neighbor in real space, separate the hoppings to nearest and second neighbors, and give the on-site energy of each center, the quantity that fabrication errors shift.

We construct a Slater--Koster model~\cite{Slater1954} of $p_x$ and $p_y$ orbitals at the moir\'e centers of a merged moir\'e photonic crystal directly from the calculated fields, and we use the model to obtain the coupling, the propagation distance, and the response of each center to the holes. A merged layer has no two weakly coupled layers as a starting point, and the dispersive bands of the layer cross the flat pair. The construction selects the localized modes by the area of their fields and gives the hopping of the localized orbitals also at these crossings. The $\sigma$ hopping decreases exponentially with the moir\'e period, as expected for localized orbitals. Bandwidths calculated for the structures of nanolaser arrays decrease by six orders of magnitude between $22^\circ$ and $2^\circ$~\cite{Luan2023}, and an exponential law has been found for the width of flat bands in a tight-binding model of gapped twisted bilayers~\cite{Zhang2025}. In one- and two-dimensional photonic superlattices made by a linear taper of the bars or rods, the flatness of moir\'e bands calculated with full-wave simulations grows exponentially with the size of the supercell and has been related to localization by disorder~\cite{Hong2026}. In the present work the exponential law is that of the hoppings in real space, which set the spread of light in the presence of loss and disorder. Predictions of our law, recorded before the calculations, agree with the hoppings at three smaller angles to within 2\%, where we changed the method at one angle after a first calculation (Sec.~\ref{sec:law}). With a loss equal at every center, light spreads over about $Q/Q_{\rm min}$ moir\'e periods before it is lost, as full-wave calculations confirm. In slabs of silicon and InGaAsP, with the radiation approximated by such a loss, the radiative $Q$ is estimated to exceed $Q_{\rm min}$ above about $5^\circ$. The model also gives the change of the radii of the holes around a center that detunes this center by $t$.

\section{Structure and Wannier model}
\subsection{Structure and eigenvalue problem}
We consider a dielectric of permittivity $\varepsilon$ with two triangular lattices of circular air holes of radius $r$ and lattice constant $a$, rotated relative to each other by $\theta$ and merged into one layer. Figure~\ref{fig:structure} shows the structure. We rotate the second lattice about the center of a hole of the first lattice. A commensurate structure is labeled by integers $(m,n)$ with $\cos\theta=(m^2+4mn+n^2)/2N$ and $N=m^2+mn+n^2$. The moir\'e lattice vectors are $\bm L_1=m\bm a_1+n\bm a_2=n\bm a_1'+m\bm a_2'$ and $\bm L_2$, obtained by rotating $\bm L_1$ by $60^\circ$, where $\bm a_i$ and $\bm a_i'$ are the primitive vectors of the two lattices [Fig.~\ref{fig:structure}(b)]. The moir\'e cell contains $N$ cells of the original lattice with moir\'e period $L_{\rm M}=\sqrt{N}a$. The holes of the two lattices coincide at the corners of the moir\'e cell, and we call these points the moir\'e centers. With equal holes in the two lattices the structure has the point group $C_{6v}$ about each center, and the mirror lines bisect the orientations of the two lattices. We calculate the bands on the path $\Gamma$--M--K--$\Gamma$ in the Brillouin zone of the moir\'e lattice [Fig.~\ref{fig:structure}(c)]. We study $(3,4)$, $(4,5)$, $(5,6)$, $(6,7)$, $(7,8)$, and $(8,9)$, which correspond to $\theta=9.43^\circ$, $7.34^\circ$, $6.01^\circ$, $5.09^\circ$, $4.41^\circ$, and $3.89^\circ$. The structure is uniform along $z$ in this section and in Sec.~\ref{sec:law}. We take $\varepsilon=2.5^2=6.25$ from the refractive index of GaN used in Ref.~\onlinecite{Raun2023}, and $r=0.2424a$ from the reported hole diameter of 80~nm and lattice constant of 165~nm.

We solve the Maxwell eigenvalue problem
\begin{equation}
\nabla\times\frac{1}{\varepsilon(\bm r)}\nabla\times\bm H=\left(\frac{\omega}{c}\right)^2\bm H
\label{eq:maxwell}
\end{equation}
for the transverse-electric (TE) modes, with $\bm H=H_z\hat{\bm z}$, using the MIT Photonic-Bands (MPB) package~\cite{Johnson2001}. Here $\bm H$ is the magnetic field, $\bm r$ the position, $\omega$ the angular frequency, and $c$ the speed of light. The operator on the left is Hermitian, and we write its matrix elements in the Wannier basis as
\begin{equation}
h_{ij}(\bm R)=a^2\langle \bm w_{i\bm 0}|\nabla\times\varepsilon^{-1}\nabla\times|\bm w_{j\bm R}\rangle,
\label{eq:hdef}
\end{equation}
so that $h$ and its eigenvalues $E=(\omega a/c)^2$ are dimensionless. Here $w_{i\bm R}$ is Wannier function $i$ in the moir\'e cell at the moir\'e lattice vector $\bm R$. The grid resolution is $32/a$ at $9.43^\circ$ and $7.34^\circ$, $48/a$ at $6.01^\circ$ and $5.09^\circ$, $64/a$ at $4.41^\circ$, and $80/a$ at $3.89^\circ$.

\begin{figure*}
\includegraphics[width=\textwidth]{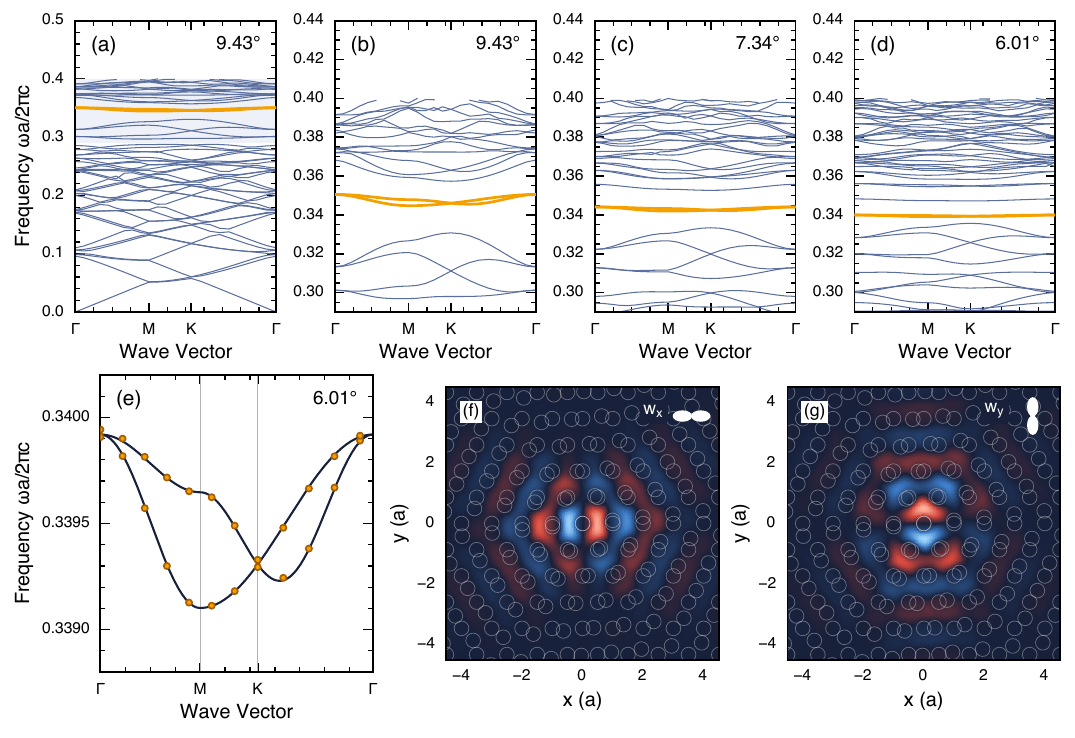}
\caption{(a) TE bands at $\theta=9.43^\circ$ from $\omega=0$, with the flat pair in gold. The shaded range is enlarged in (b). (b)--(d) TE bands at $\theta=9.43^\circ$, $7.34^\circ$, and $6.01^\circ$ around the flat pair (gold). (e) The pair at $6.01^\circ$ (gold points) and the bands of the Slater--Koster model with the Wannier parameters at resolution $32/a$ (line). (f), (g) Wannier functions $w_x$ and $w_y$ of the pair at $6.01^\circ$ and resolution $48/a$, in the frame where the hopping matrices have the form of Eq.~(\ref{eq:sk}). Red and blue show the sign of $H_z$ on a navy background for zero, the circles are the holes, and the icons mark the $p_x$ and $p_y$ character.}
\label{fig:bands}
\end{figure*}

\subsection{Wannier functions}\label{sec:wannier}
We construct the Wannier functions from the Bloch modes $\bm H_{n\bm k}(\bm r)=e^{i\bm k\cdot\bm r}\bm u_{n\bm k}(\bm r)$ of $J$ bands, with $J=2$ for the flat pair. We use the magnetic field because the permeability is 1 everywhere, and the operator of Eq.~(\ref{eq:maxwell}) is then Hermitian with the inner product $\langle\bm H|\bm H'\rangle=\int\bm H^*\cdot\bm H'\,d\bm r$ over the moir\'e cell. On an $L\times L$ mesh of wave vectors $\bm k$ in the moir\'e Brillouin zone, Wannier function $i$ in the cell at $\bm R$ is
\begin{equation}
\bm w_{i\bm R}(\bm r)=\frac{1}{L^2}\sum_{\bm k}e^{-i\bm k\cdot\bm R}\sum_{n=1}^{J}\bm H_{n\bm k}(\bm r)\,U_{ni}(\bm k),
\label{eq:wannier}
\end{equation}
where $U(\bm k)$ is a $J\times J$ unitary matrix at each $\bm k$ and the Bloch modes are normalized to 1 over the moir\'e cell. The matrices $U(\bm k)$ minimize the spread $\Omega=\sum_i\left(\langle r^2\rangle_i-\langle\bm r\rangle_i^2\right)$ of the Wannier functions~\cite{Marzari1997}. We calculate the overlaps $M_{mn}(\bm k,\bm b)=\langle\bm u_{m\bm k}|\bm u_{n,\bm k+\bm b}\rangle$ between neighboring points $\bm k$ and $\bm k+\bm b$ of the mesh from the fields of MPB, and Wannier90~\cite{Pizzi2020} minimizes $\Omega$ from these overlaps. Substitution of Eq.~(\ref{eq:wannier}) into Eq.~(\ref{eq:hdef}) gives
\begin{equation}
h_{ij}(\bm R)=\frac{1}{L^2}\sum_{\bm k}e^{-i\bm k\cdot\bm R}\sum_{n=1}^{J}U^*_{ni}(\bm k)\,\lambda_{n\bm k}\,U_{nj}(\bm k),
\label{eq:hr}
\end{equation}
where $\lambda_{n\bm k}=(\omega_{n\bm k}a/c)^2$ are the eigenvalues from MPB. The hoppings thus follow from the eigenvalues and the matrices $U(\bm k)$, with no fit to the bands.

We start the minimization from two gauges that need no starting orbitals, the transport gauge of the discrete adiabatic transport~\cite{Hamai2026} and the SCDM~\cite{Damle2015}. The transport gauge transports the Bloch modes from $\Gamma$ along the two directions of the mesh and uses only the overlaps, and the SCDM projects functions localized at grid points chosen from the fields at $\Gamma$ onto the $J$ bands. The two gauges lead to one minimum of $\Omega$, equal to five digits in the uniform structure and in the slab, and to one set of Slater--Koster parameters (Appendix~\ref{app:wannier}).

At each wave vector we keep the $J$ modes whose fields occupy the smallest area. We measure this area by the area fraction $A=1/(N_{\rm g}\sum_\ell p_\ell^2)$, where $p_\ell$ is the normalized $|H_z|^2$ at grid point $\ell$ and $N_{\rm g}$ is the number of grid points. For a field spread uniformly over a part of the cell, $A$ equals the fraction of the cell covered by that part. At $4.41^\circ$ the pair mixes with a dispersive band at 12 of the 36 wave vectors, and after a first calculation with the two modes of smallest $A$ we changed to the disentanglement~\cite{Souza2001} of the four modes nearest to the pair. At $3.89^\circ$ the record of the prediction fixed this construction in advance (Supplemental Material~\cite{SM}). The selection at the other angles and the disentanglement are given in Appendix~\ref{app:wannier}.

The hoppings to nearest neighbors converge on coarse meshes of wave vectors, and a coarse mesh reduces the cost, because each wave vector requires a full calculation of the large moir\'e cell. We use $L=6$ from $9.43^\circ$ to $4.41^\circ$ and $L=3$ at $3.89^\circ$, and the $3\times3$ points of the $6\times6$ mesh give $t_\sigma$ within 0.3\% (Appendix~\ref{app:wannier}).

We read the hopping parameters from the eigenvalues of the Hermitian part of the $J\times J$ block $T(\bm R)$ of the hoppings, which a unitary transformation of the Wannier functions common to all cells leaves unchanged (Appendix~\ref{app:wannier}). Small differences convert to frequency to first order as $\Delta f\simeq\Delta\lambda/(8\pi^2 f)$ in units of $\omega a/2\pi c$, where $f$ is the frequency of the pair. In the slab we use the three components of $\bm H$ on a grid that includes the air layers (Appendix~\ref{app:slab}).

\subsection{Artificial atom at the moir\'e center}\label{sec:atom}
The flat pair consists of two modes localized at the moir\'e center. Figure~\ref{fig:bands}(a) shows all TE bands at $9.43^\circ$ from $\omega=0$. The pair, bands 38 and 39, lies above 37 bands folded into the moir\'e Brillouin zone. Figures~\ref{fig:bands}(b)--\ref{fig:bands}(d) show the bands along the path, where the pair is separated from the other bands at $9.43^\circ$, $7.34^\circ$, and $6.01^\circ$. On the mesh of the Wannier calculation at $6.01^\circ$ and $5.09^\circ$ the band index of the pair changes, and we follow the pair by its localization (Sec.~\ref{sec:wannier}). The two Wannier functions of the pair in Figs.~\ref{fig:bands}(f) and \ref{fig:bands}(g) are centered at the moir\'e center and change sign under $x\to-x$ and $y\to-y$, respectively. Thus the pair has the form of $p_x$ and $p_y$ orbitals, although no atom is present at the center.

The Wannier functions of the pair give a Slater--Koster model with two hopping parameters, the $\sigma$ hopping $t_\sigma$ and the $\pi$ hopping $t_\pi$. At each angle the two Wannier functions are centered at the origin. The $2\times2$ matrices $T(\bm R)$ with elements $h_{ij}(\bm R)$ at the six nearest-neighbor vectors $\bm R$ have the form
\begin{equation}
T(\bm R)=t_\sigma\,\hat{\bm n}\hat{\bm n}^{\rm T}+t_\pi\left(1-\hat{\bm n}\hat{\bm n}^{\rm T}\right),
\label{eq:sk}
\end{equation}
with $\hat{\bm n}=\bm R/|\bm R|$, where the superscript T denotes the transpose and $1$ is the $2\times2$ unit matrix. The form of Eq.~(\ref{eq:sk}) and the rotation of the matrices with $\hat{\bm n}$ follow from the calculated fields alone, with no symmetry imposed. One unitary rotation of the pair, common to the six directions, brings the six matrices to the form of Eq.~(\ref{eq:sk}), with a root-mean-square residual of the matrix elements of 0.12\%--0.24\% of $t_\sigma$ at the four angles from $9.43^\circ$ to $5.09^\circ$. The form of Eq.~(\ref{eq:sk}) follows from the $C_{6v}$ symmetry of the structure, because each nearest-neighbor vector lies on a mirror line, and the residual measures the numerical accuracy of the construction. Figures~\ref{fig:bands}(f) and \ref{fig:bands}(g) show the Wannier functions after this rotation. Table~\ref{tab:sk} lists the parameters together with the on-site energy $E_0=\mathrm{Tr}\,h(\bm 0)/2$. Appendix~\ref{app:wannier} gives the variation of the blocks over the six directions and a small splitting of the on-site block by the grid.

\begin{table}
\caption{Slater--Koster parameters of the flat pair for $\varepsilon=6.25$, in the dimensionless units of $E=(\omega a/c)^2$. From $6.01^\circ$ to $3.89^\circ$ the sign of $t_\pi$ is not determined, with $|t_\pi|\le2\times10^{-5}$. The values at $4.41^\circ$ and $3.89^\circ$ are from the disentangled subspace at the resolutions $64/a$ and $80/a$ (Appendix~\ref{app:wannier}).}
\label{tab:sk}
\begin{ruledtabular}
\begin{tabular}{ccccc}
$\theta$ & $L_{\rm M}/a$ & $E_0$ & $t_\sigma\ (10^{-3})$ & $t_\pi\ (10^{-3})$ \\
\hline
$9.43^\circ$ & 6.083 & 4.764 & 25.6 & 1.89 \\
$7.34^\circ$ & 7.810 & 4.644 & 9.73 & 0.24 \\
$6.01^\circ$ & 9.539 & 4.549 & 3.64 & $0.00$ \\
$5.09^\circ$ & 11.269 & 4.473 & 1.36 & $-0.02$ \\
$4.41^\circ$ & 13.000 & 4.411 & 0.505 & $-0.01$ \\
$3.89^\circ$ & 14.731 & 4.359 & 0.188 & $-0.003$ \\
\end{tabular}
\end{ruledtabular}
\end{table}

The levels of the model at the high-symmetry points $\Gamma$, K, and M are
\begin{align}
E_\Gamma&=E_0+3(t_\sigma+t_\pi) & &\text{(twofold)},\\
E_{\rm K}&=E_0-\tfrac{3}{2}(t_\sigma+t_\pi) & &\text{(twofold)},\\
E_{\rm M}&=E_0-3t_\sigma+t_\pi,\quad E_0+t_\sigma-3t_\pi. & &
\end{align}
For small $t_\pi$ the width of the pair is $6t_\sigma$ in $(\omega a/c)^2$. Figure~\ref{fig:bands}(e) compares the pair at $6.01^\circ$ with the bands of the model, and the model reproduces the calculated bands to within 5\% of the width at the three angles from $9.43^\circ$ to $6.01^\circ$ (Appendix~\ref{app:wannier}).

The two-orbital model also describes the pair where a dispersive band crosses the pair. At $5.09^\circ$ the area fraction separates the two localized modes, with $A=0.036$--0.037 on the whole $6\times6$ mesh, from the dispersive mode, with $A\geq0.215$. The model from the two modes of smallest $A$ reproduces the levels of the pair at $\Gamma$, M, and K at resolution $48/a$ to $7\times10^{-6}$ in $\omega a/2\pi c$. On a line that an in-plane mirror maps onto itself, the dispersive band opens a gap only with the orbital of equal parity under that mirror (Appendix~\ref{app:wannier}).

\begin{figure}
\includegraphics[width=\columnwidth]{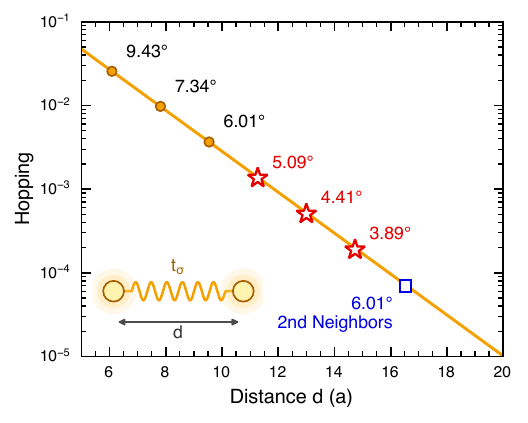}
\caption{Hopping as a function of the distance $d$ between the centers. Filled circles show $t_\sigma$ at the three angles that determine the line, with $d=L_{\rm M}$. The stars show $t_\sigma$ at $5.09^\circ$, $4.41^\circ$, and $3.89^\circ$, calculated after the predictions were recorded (Table~\ref{tab:pred}). The predictions at $4.41^\circ$ and $3.89^\circ$ are from the lines through four and five angles, which differ from the line shown by 2\% and 4\% at these distances. The open square shows the largest eigenvalue of the hopping matrix to the second neighbors at $6.01^\circ$, with $d=\sqrt{3}L_{\rm M}$. The inset illustrates two centers at the distance $d$ coupled by $t_\sigma$.}
\label{fig:law}
\end{figure}

\section{Exponential dependence of the coupling}\label{sec:law}
The $\sigma$ hopping decreases exponentially with the distance between the centers, the form expected for an overlap through the tails of localized orbitals, and the Wannier functions give its decay length and prefactor. The Wannier functions of insulators with time-reversal symmetry are exponentially localized~\cite{Brouder2007}, and their decay has been found to be a power law times an exponential~\cite{He2001}. Figure~\ref{fig:law} shows the hopping as a function of the distance between the centers, which equals $L_{\rm M}$ for the nearest neighbors. A linear fit to the three points at $9.43^\circ$, $7.34^\circ$, and $6.01^\circ$ has a slope of $-0.563/a$ in $\ln t_\sigma$, which corresponds to a decay length of $1.8a$. The line obtained from the nearest neighbors also gives the hopping to the second neighbors at the distance $\sqrt{3}L_{\rm M}$. At $6.01^\circ$ this distance is $16.5a$, the line gives $7.2\times10^{-5}$, and the Wannier functions at resolution $48/a$ give $7.0\times10^{-5}$ for the largest eigenvalue of the hopping matrix.

The decay length is a property of the moir\'e structure as a whole. The gap below the pair decreases by a factor of four between $9.43^\circ$ and $6.01^\circ$, while the slope stays constant, and a local model of the structure has no imaginary part of the wave vector at the frequency of the pair (Appendix~\ref{app:wannier}). The amplitude of the Wannier functions decays toward a neighbor 5\%--23\% faster than the hopping at $6.01^\circ$ and $5.09^\circ$, and this difference is not explained. In gapped twisted bilayers the exponent has been related to the decay of a state inside the gap~\cite{Zhang2025}. In the merged structure the Wannier functions give the decay length from the fields with no model of the local structure.

The exponential law predicted the hopping at three smaller angles before the calculations, and Table~\ref{tab:pred} compares the recorded predictions with the calculations. The Supplemental Material~\cite{SM} lists the records with the times of their commits to a version-controlled repository and the changes of the method made after each calculation. The predictions at $5.09^\circ$, $4.41^\circ$, and $3.89^\circ$ are from the lines through three, four, and five angles, and the hopping agrees with them to 1.9\%, 1.4\%, and 0.9\%. At $4.41^\circ$ the first calculation, at $48/a$, gave a value 5.6\% above the prediction, and the value in Table~\ref{tab:pred} is from the resolution and the subspace that we chose after this calculation, because the grid of $48/a$ splits the doublets by the width of the pair and the pair mixes with dispersive bands near $\Gamma$ and K (Appendix~\ref{app:wannier}). At $3.89^\circ$ we repeated the calculation at $80/a$ by the rule recorded with the prediction.

The agreement with the predictions measures how well the law extrapolates at these angles and is not a general bound on the error of the law. All three calculations lie well inside the 95\% prediction intervals of the lines, $\pm13\%$, $\pm5.8\%$, and $\pm4.1\%$ at $5.09^\circ$, $4.41^\circ$, and $3.89^\circ$ . The hopping itself changes by 0.2\%--0.4\% with the resolution and by 0.3\%--0.9\% with the choice of the subspace, and differs by 3\% from a direct fit of the levels at $5.09^\circ$. The exponential law holds for the hopping, while the on-site energy has no such simple dependence on the angle in this range (Appendix~\ref{app:wannier}).

\begin{table}
\caption{Recorded predictions of the exponential law and the calculations in the uniform structure. The prediction at $5.09^\circ$ is from the line through $9.43^\circ$, $7.34^\circ$, and $6.01^\circ$, the predictions at $4.41^\circ$ from the line through these angles and $5.09^\circ$, and the prediction at $3.89^\circ$ from the line through the five angles from $9.43^\circ$ to $4.41^\circ$. The difference is that of the calculation from the prediction.}
\label{tab:pred}
\begin{ruledtabular}
\begin{tabular}{lcccc}
Quantity & $\theta$ & Predicted & Calculated & Difference \\
\hline
$t_\sigma\ (10^{-4})$ & $5.09^\circ$ & 13.83 & 13.57 & $-1.9\%$ \\
$t_\sigma\ (10^{-4})$ & $4.41^\circ$ & 5.12 & 5.05 & $-1.4\%$ \\
\quad levels at $\Gamma$ and K & & & 4.98\footnotemark[1] & $-2.7\%$ \\
$t_\sigma\ (10^{-4})$ & $3.89^\circ$ & 1.90 & 1.88 & $-0.9\%$ \\
\quad levels at $\Gamma$ and K & & & 1.90\footnotemark[1] & $-0.1\%$ \\
\end{tabular}
\end{ruledtabular}
\footnotetext[1]{The levels give $(E_\Gamma-E_{\rm K})/4.5=t_\sigma+t_\pi=4.87$ at $4.41^\circ$ and 1.87 at $3.89^\circ$, and the values are $t_\sigma$ with $t_\pi=-0.11$ and $-0.03$ from the Wannier functions. The sign of $t_\pi$ is not determined at these angles (Table~\ref{tab:sk}), and with $t_\pi=0$ the differences are $-4.9\%$ and $-1.8\%$.}
\end{table}

\begin{figure*}
\includegraphics[width=\textwidth]{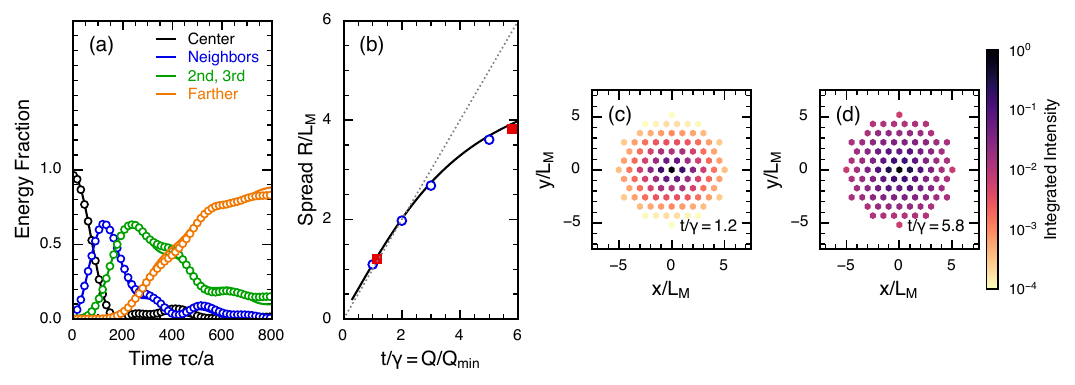}
\caption{Full-wave test in the uniform structure at $9.43^\circ$, a cell of 320 centers with periodic boundaries, with the Wannier function $w_0$ as the initial field. (a) Fraction of the energy on the excited center, its six neighbors, the second and third shells, and farther centers, as a function of time without loss. Symbols are the full wave and lines the Wannier model. (b) Root-mean-square distance $R$ of the time-integrated intensity from the excited center as a function of $t/\gamma=Q/Q_{\rm min}$. The line is the model integrated over the whole time of the calculation, and the comparison in the text integrates the model over the same time as the full wave with absorption. Open circles show the lossless full wave weighted with $e^{-4\pi\gamma\tau}$, and filled squares show the full wave with absorption. The dotted line is $R=(t/\gamma)L_{\rm M}$. Above $t/\gamma\approx4$ the periodic cell of about $16L_{\rm M}$ limits $R$ equally in the full wave and in the model. (c), (d) Time-integrated intensity on each center in the full wave with absorption at $t/\gamma=1.2$ and 5.8, relative to its maximum.}
\label{fig:wfdemo}
\end{figure*}

The $\pi$ hopping decreases faster than the $\sigma$ hopping. The ratio $t_\pi/t_\sigma$ is 0.07 at $9.43^\circ$ and 0.025 at $7.34^\circ$. At $6.01^\circ$ and $5.09^\circ$ the magnitude of $t_\pi$ is below $2\times10^{-5}$, at most 1.5\% of $t_\sigma$, and the calculations do not determine its sign. Thus, within the numerical accuracy, only $t_\sigma$ remains at small angles.

The law also predicts the group velocity of the Dirac cone at K, through $t_\sigma$ and the Slater--Koster model. The calculation lies 0.6\% below the recorded prediction at $5.09^\circ$, after a correction of the fit of the cone, and 7\% below at $4.41^\circ$, where the grid limits the accuracy (Appendix~\ref{app:wannier} and Supplemental Material~\cite{SM}).

\section{Quality factor and propagation between centers}\label{sec:slab}

\subsection{Quality factor needed for coupling}\label{sec:qmin}
The ratio of the coupling to the loss gives the distance that light travels between the centers before it is lost. With the quality factor $Q$ of a localized mode, $\gamma=f/2Q$ is the decay rate in units of frequency, where $f=\omega a/2\pi c$ is the frequency. The field amplitude decays as $e^{-2\pi\gamma\tau}$ with the time $\tau$, the intensity as $e^{-4\pi\gamma\tau}$, and $\gamma$ equals the half width at half maximum of the resonance. In the rest of this paper $t$ denotes $t_\sigma+t_\pi$ converted to frequency, $t=(t_\sigma+t_\pi)/8\pi^2f$ with $t_\sigma$ and $t_\pi$ in units of $E=(\omega a/c)^2$. The levels give this combination through $E_\Gamma-E_{\rm K}=4.5(t_\sigma+t_\pi)$ and, for the frequencies, through $\Sigma_\Gamma-\Sigma_{\rm M}=8t$, where $\Sigma$ is the sum of the two levels of the pair at a wave vector. The ratio $t/\gamma$ equals $Q/Q_{\rm min}$ with $Q_{\rm min}=f/2t$, and with a loss that is independent and equal at every center light spreads over about $(Q/Q_{\rm min})L_{\rm M}$, as the next subsection shows. The ratio gives the scale of the crossover between coupled and isolated cavities, because the propagation of light through the moir\'e lattice also depends on the number of neighbors, the bandwidth, and the loss at each wave vector.

\subsection{Full-wave test of the propagation}\label{sec:fullwave}
Full-wave calculations confirm both the dynamics of the Wannier model and the meaning of $Q_{\rm min}$. We used the uniform structure at $9.43^\circ$, where an absorption of the dielectric replaces the radiation and determines $Q$, and calculated with Meep~\cite{Oskooi2010} a cell of 320 centers with periodic boundaries, which needs no absorbing boundary layers. At $\tau=0$ the field $H_z$ equals one Wannier function $w_0$ of the pair, up to the cutoff and the interpolation onto the grid, and the electric field vanishes. We recorded the energy on each center (Appendix~\ref{app:fullwave}). The model propagates the same initial state with the hopping matrices of the same gauge and the frequencies $\omega=E^{1/2}$. Figure~\ref{fig:wfdemo}(a) shows that the energy leaves the excited center within the time $\tau c/a\approx150$ and reaches the second and third shells at $\tau c/a\approx250$. The full wave follows the model on all shells to within 0.04 of the total energy up to $\tau c/a=300$ and to within 0.06 up to $\tau c/a=800$.

The time-integrated intensity with a decay rate $\gamma$ gives the distance that light spreads before it is lost [Fig.~\ref{fig:wfdemo}(b)]. With the energy $P_j(\tau)$ on center $j$ at $\bm r_j$, which is the population in the model, we define the time-integrated intensity and its root-mean-square distance from the excited center at $\bm r_0$ as
\begin{equation}
I_j=\int_0^\infty P_j(\tau)\,d\tau,\qquad R^2=\frac{\sum_j|\bm r_j-\bm r_0|^2I_j}{\sum_jI_j}.
\label{eq:R}
\end{equation}
On a periodic lattice $|\bm r_j-\bm r_0|$ is the shortest distance, and in the full wave with absorption the time integral ends at the time given in Appendix~\ref{app:fullwave}. The second moment of the intensity in the lossless lattice grows as $\tau^2$, and the weight $e^{-4\pi\gamma\tau}$ of the loss gives $R=C_R(t/\gamma)L_{\rm M}$ (Appendix~\ref{app:fullwave}). The coefficient $C_R$ lies between 0.98 and 1.22 in this model. With an absorption, the decay of the total energy gives $t/\gamma=1.2$ and 5.8, and $R$ agrees to within 3\% with that of the model integrated over the same time, as does the lossless full wave weighted with $e^{-4\pi\gamma\tau}$. At $t/\gamma=1.2$ the light stays on the excited center and its neighbors [Fig.~\ref{fig:wfdemo}(c)], while at $t/\gamma=5.8$ it spreads over many centers [Fig.~\ref{fig:wfdemo}(d)]. The test uses an absorption in a structure uniform along $z$, and Sec.~\ref{sec:radiation} compares this loss with the radiation of a slab, which depends on the wave vector.

\subsection{Hopping in the silicon slab}
\begin{figure*}
\includegraphics[width=\textwidth]{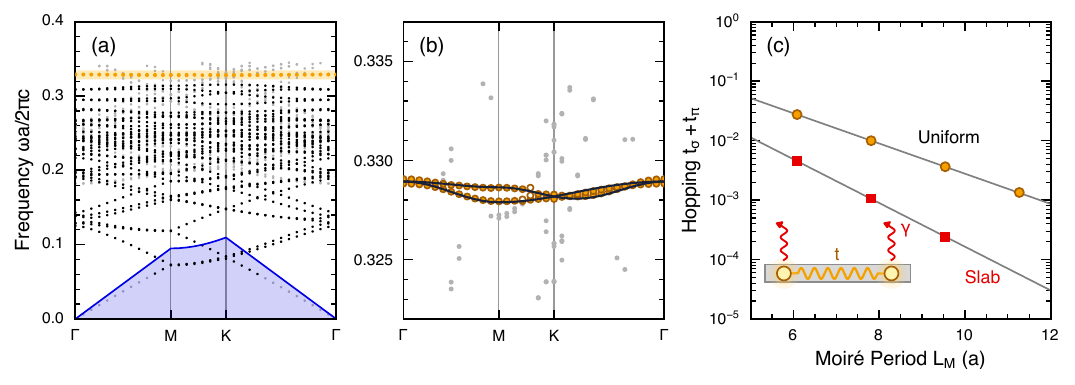}
\caption{Silicon slab. (a) Bands of the supercell at $9.43^\circ$ and resolution $24/a$, even under $z\to-z$: the pair (gold, $A<0.1$, with $A$ from the electric energy density summed over $z$), other modes with more than half of the electric energy in the slab (black), and modes of the periodically repeated air layers (gray). The blue line is the light line folded into the moir\'e Brillouin zone. Bands above 0.345 are not shown, and the gold range is enlarged in (b). (b) The pair (gold), the other modes within 0.006 of $\omega a/2\pi c=0.3284$ (gray), and the nearest-neighbor Slater--Koster bands with the Wannier parameters of the slab (navy). Open circles are modes in which the pair mixes with a mode of the air layers ($0.1\le A<0.5$). (c) $t_\sigma+t_\pi$ as a function of the moir\'e period in the uniform structure (circles) and the silicon slab (squares), with lines fitted to the three points at $9.43^\circ$, $7.34^\circ$, and $6.01^\circ$. The error bars are the standard deviations over the in-plane grids, without the systematic uncertainty of 12\% from the height of the supercell, which is smaller than the symbols. The inset illustrates the coupling $t$ and the radiation $\gamma$.}
\label{fig:slab}
\end{figure*}

The flat pair survives in a silicon slab, and the hopping decreases exponentially with a decay length of $1.2a$. We consider a slab of thickness $h=0.5a$ in air, with $\varepsilon=12.1$ and the hole radius $r=0.2424a$ of the uniform structure [Fig.~\ref{fig:structure}(d)]. We calculate the modes even under the mirror $z\to-z$ in a supercell of height $4a$ along $z$ and select the pair among the bands of the periodically repeated air layers (Appendix~\ref{app:slab}). The Wannier functions give $t_\sigma=4.63\times10^{-3}$ and $t_\pi=-2.7\times10^{-4}$ at $9.43^\circ$, and $t_\sigma=1.10\times10^{-3}$ and $t_\pi=-2.7\times10^{-5}$ at $7.34^\circ$. Table~\ref{tab:slab} lists $t_\sigma+t_\pi=(E_\Gamma-E_{\rm K})/4.5$ from the levels on several in-plane grids. Heights of the supercell from $5a$ to $8a$ change these values by up to 12\%. We take this largest change among the calculated heights as the systematic uncertainty, and the value is not a bound on the error. A fit through the three angles gives a slope of $-0.846/a$ in $\ln(t_\sigma+t_\pi)$ [Fig.~\ref{fig:slab}(c)], and the decay length lies between $1.09a$ and $1.29a$ within this uncertainty.

The levels in Meep, in an open cell with no modes of an air layer, check the hopping independently. The difference between the summed levels at $\Gamma$ and M lies 3\% and 1\% below the model at $9.43^\circ$ and $7.34^\circ$, and 10\% to 23\% below the model at $6.01^\circ$, where the check supports only the scale of the hopping (Appendix~\ref{app:q}).

\begin{table}
\caption{Hopping and radiative decay rate in the silicon slab. $N_{\rm s}$ is the number of in-plane grids used. The value of $t_\sigma+t_\pi$ is $(E_\Gamma-E_{\rm K})/4.5$ in the dimensionless units of $E=(\omega a/c)^2$, with the standard deviation over the grids in parentheses. The systematic uncertainty of 12\% from the height of the supercell is not included. $\Delta f$ is $t_\sigma+t_\pi$ converted to $\omega a/2\pi c$. $Q$ is the mean of the four modes at $\Gamma$ and M, and $f/2Q$ uses this mean. At $6.01^\circ$ the range of $f/2Q$ is from the resolutions $29/a$, $35/a$, and $43.8/a$. $^{\rm a}$At $5.09^\circ$, from the summed levels at $\Gamma$ and M in Meep at $29.1/a$. $Q_{\rm min}=f/2\Delta f$ is the quality factor needed for coupling.}
\label{tab:slab}
\begin{ruledtabular}
\begin{tabular}{ccccccc}
$\theta$ & $N_{\rm s}$ & $t_\sigma+t_\pi$ & $\Delta f$ & $f/2Q$ & $t/\gamma$ & $Q_{\rm min}$ \\
 & & $(10^{-4})$ & $(10^{-6})$ & $(10^{-6})$ & & \\
\hline
$9.43^\circ$ & 8 & 44.9(3) & 173 & 6.0 & 29 & 950 \\
$7.34^\circ$ & 7 & 10.59(6) & 41 & 4.8 & 8.6 & 3930 \\
$6.01^\circ$ & 5 & 2.41(8) & 9.5 & 2.6--4.0 & 2.4--3.6 & $1.7\times10^4$ \\
$5.09^\circ$ & -- & -- & 2.4$^{\rm a}$ & 2.3 & 1.1 & $6.6\times10^4$ \\
\end{tabular}
\end{ruledtabular}
\end{table}

\begin{figure}
\includegraphics[width=\columnwidth]{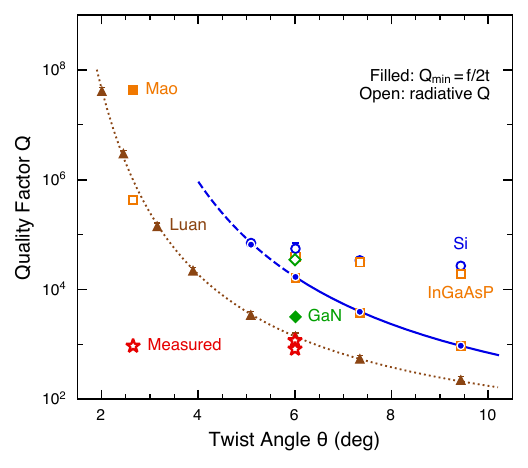}
\caption{Quality factor needed for a lattice of coupled cavities, $Q_{\rm min}=f/2t$ (filled symbols), and the radiative $Q$ of the periodic structures (open symbols), as functions of the twist angle. Within the uniform-loss approximation, light spreads over many centers when $Q$ lies well above $Q_{\rm min}$. Blue circles: silicon slab of Table~\ref{tab:slab}, with a fit of $\ln Q_{\rm min}$ linear in $L_{\rm M}$, solid over the calculated angles and dashed down to $4^\circ$. The bars at $6.01^\circ$ and $5.09^\circ$ are the ranges of the mean $Q$ over the calculations of Table~\ref{tab:meep}. Orange squares: InGaAsP slab with the holes and thickness of Ref.~\onlinecite{Mao2021} at $9.43^\circ$, $7.34^\circ$, and $6.01^\circ$, from the levels at $\Gamma$ and M and $Q$ in Meep, and the structure of Ref.~\onlinecite{Mao2021} at $2.65^\circ$ from the reported bandwidth and $Q$. Green diamonds: GaN slab of Ref.~\onlinecite{Raun2023} at $6.01^\circ$ and the reported $Q$ at $6^\circ$. Brown triangles: $Q_{\rm min}$ of the structure of Ref.~\onlinecite{Luan2023} from the bandwidths read from its Fig.~S4, with an exponential fit (dotted). For the reported bandwidths the bars show the range from reading the bandwidth as the width of the lower or the upper band of the model. Red stars: quality factors measured below threshold, about 940 at $2.65^\circ$ (Ref.~\onlinecite{Mao2021}) and 1175 and 829 at $6^\circ$ (Ref.~\onlinecite{Raun2023}).}
\label{fig:qmin}
\end{figure}

\subsection{Radiation of the silicon slab}\label{sec:radiation}
The long moir\'e period folds the light line to low frequencies, and radiation channels are open above the folded light line. The maximum of the folded light line, $\omega a/2\pi c=2a/3L_{\rm M}$ at K, is 0.110 at $9.43^\circ$, while the pair lies at 0.328, and the pair is a set of guided resonances of the slab~\cite{Johnson1999,Fan2002}, for which we calculated finite radiative losses. We calculated $Q$ of the four modes at $\Gamma$ and M with Meep in a cell with perfectly matched layers (Appendix~\ref{app:q}). Each Wannier function contains the modes of the whole Brillouin zone, and we make the approximation that every center loses energy independently at the rate given by the mean $Q$ at $\Gamma$ and M. Table~\ref{tab:slab} compares $\gamma$ with the hopping converted to frequency. The ratio $t/\gamma$ decreases from 29 at $9.43^\circ$ to 2.4--3.6 at $6.01^\circ$, where $Q$ has not converged with the resolution. With an absorber in place of the perfectly matched layer at $35/a$ the mean $Q$ at $6.01^\circ$ is larger, and $t/\gamma=4.2$.

The quality factors at other wave vectors support the approximation at $9.43^\circ$ and $7.34^\circ$. We fitted a loss matrix to the rates of the pair at eight wave vectors, which lie within 27\% of their mean (Appendix~\ref{app:q}). The fitted loss changes $R$ by at most 7\% from $R$ with a uniform loss for $t/\gamma$ from 2 to 30, while a uniform loss at the smallest or the largest rate changes $R$ by up to 21\%. At $6.01^\circ$ and $5.09^\circ$ the levels do not determine the loss matrix, and the sums of the two rates leave the difference between the losses along and across the bonds open. At $5.09^\circ$ a difference equal to that of the two rates calculated at M changes $R$ by $-2\%$ to $+15\%$ and shifts the crossover by $0.1^\circ$--$0.2^\circ$. This estimate is conditional, because the difference at M contains a part from the grid (Appendix~\ref{app:q}).

The radiative $Q$ of the silicon slab is estimated to exceed $Q_{\rm min}$ above about $5^\circ$ (Fig.~\ref{fig:qmin}). The quality factor $Q_{\rm min}$ increases from 950 at $9.43^\circ$ to $1.7\times10^4$ at $6.01^\circ$ (Table~\ref{tab:slab}) and follows a line in $\ln Q_{\rm min}$ against $L_{\rm M}$ (Table~\ref{tab:design}), while the radiative $Q$ increases more slowly. Before the calculation of the slab at $5.09^\circ$ gave a result, we recorded the value $t/\gamma=0.69$--1.22 given by a linear fit of $\ln(t/\gamma)$ in $L_{\rm M}$ through the three larger angles. Three calculations at $5.09^\circ$ with different resolutions and absorbing layers give $t/\gamma=1.02$--1.13. The two records with the perfectly matched layer become unstable, and the stable record with an absorber gives 1.02--1.04. A line through $6.01^\circ$ and $5.09^\circ$ then reaches $t=\gamma$ at $\theta=5.0^\circ$--$5.1^\circ$ (Appendix~\ref{app:q}). Below the crossover angle the centers of the silicon slab radiate before they couple.

These results rest on evidence of different strength. The exponential decrease and the scale of $t$ are robust against the in-plane grid and the height of the supercell. The crossover at about $5^\circ$ is an estimate within the approximation of an equal loss. The $Q$ of the single modes is the least certain, because the values at $9.43^\circ$ and $6.01^\circ$ have not converged with the resolution (Appendix~\ref{app:q}).

\begin{table*}
\caption{Slabs of the experiments. $A$ is the area fraction of the pair at $\Gamma$, M, and K, and $\Delta f$ is $t_\sigma+t_\pi$ in $\omega a/2\pi c$ from the summed levels at $\Gamma$ and M. The calculated $Q$ is the mean radiative $Q$ of the four modes at $\Gamma$ and M of the periodic structure, and the measured $Q$ is from the linewidth below threshold. $t/\gamma$ equals the calculated $Q$ divided by $Q_{\rm min}$. InGaAsP and GaN denote slabs with the holes and thicknesses of Refs.~\onlinecite{Mao2021} and \onlinecite{Raun2023}, calculated in this work, and the rows marked with a reference give the structure of that reference with its reported values.}
\label{tab:exp}
\begin{ruledtabular}
\begin{tabular}{lccccccc}
Structure & $\theta$ & $A$ & $\Delta f\ (10^{-5})$ & $Q_{\rm min}$ & Calc.\ $Q$ & $t/\gamma$ & Measured $Q$ \\
\hline
InGaAsP & $9.43^\circ$ & 0.08 & 18.4\footnotemark[1] & 930 & $(1.8$--$2.0)\times10^4$ & 20 & -- \\
 & $7.34^\circ$ & 0.056 & 4.5 & 3750 & $3.1\times10^4$ & 8.4 & -- \\
 & $6.01^\circ$ & 0.04 & 1.04 & $1.6\times10^4$ & $4.0\times10^4$ & 2.5 & -- \\
Ref.~\onlinecite{Mao2021} & $2.65^\circ$ & -- & -- & $(3.7$--$4.9)\times10^7$\,\footnotemark[2] & $4.3\times10^5$\,\cite{Mao2021} & 0.01 & 940\,\cite{Mao2021} \\
GaN & $9.43^\circ$ & $\ge0.12$\footnotemark[3] & -- & -- & $2.6\times10^4$\footnotemark[4] & -- & -- \\
 & $7.34^\circ$ & 0.08--0.12 & --\footnotemark[5] & -- & $3.8\times10^4$\footnotemark[4] & -- & -- \\
 & $6.01^\circ$ & 0.06--0.08 & 5.8 & 3200 & $3.0\times10^4$ & 9.3 & 829, 1175\,\cite{Raun2023} \\
Ref.~\onlinecite{Luan2023} & $9.43^\circ$ & 0.12--0.16 & -- & $\approx220$\,\footnotemark[2] & -- & -- & -- \\
\end{tabular}
\end{ruledtabular}
\footnotetext[1]{Meep; MPB gives 19.0.}
\footnotetext[2]{From the calculated bandwidth of the reference, with $t$ between $W/6$ and $W/4.5$.}
\footnotetext[3]{0.12 at $\Gamma$; no mode at M has $A$ below 0.14.}
\footnotetext[4]{Modes at $\Gamma$.}
\footnotetext[5]{The levels deviate from the nearest-neighbor model.}
\end{table*}

\section{Experimental structures and fabrication tolerance}\label{sec:exp}

\subsection{Slabs of the experiments}
The crossover angle depends on the material and the thickness, and Table~\ref{tab:exp} summarizes the slabs used in three experiments. The membranes of Refs.~\onlinecite{Mao2021,Luan2023} are InGaAsP with $\varepsilon=11.9$. For the holes of radius $r=0.24a$ and the thickness of about $0.42a$ of Ref.~\onlinecite{Mao2021}, the pair is localized at $9.43^\circ$, $7.34^\circ$, and $6.01^\circ$, and $t/\gamma$ decreases from 20 to 2.5. The line through the three angles reaches $t=\gamma$ near $5.2^\circ$, close to the silicon slab. The hoppings from the levels in Meep and in MPB agree to 3\%. In this slab the levels at $\Gamma$, M, and K agree with the nearest-neighbor model (Appendix~\ref{app:slab}), and we use the levels at $\Gamma$ and M.

In a slab of lower index the pair localizes only at smaller angles. The pair of the GaN membrane of Ref.~\onlinecite{Raun2023} forms a lattice of localized orbitals between $7.34^\circ$ and $6.01^\circ$ (Appendix~\ref{app:slab}). At $6.01^\circ$ Meep gives a mean $Q$ of $3.0\times10^4$, close to the $(3$--$4)\times10^4$ calculated in Ref.~\onlinecite{Raun2023}, and $t/\gamma=9.3$. A merged moir\'e crystal acts as a lattice of coupled cavities in a window of angles, bounded above by the localization of the pair and below by the radiative decay.

\begin{figure}
\includegraphics[width=\columnwidth]{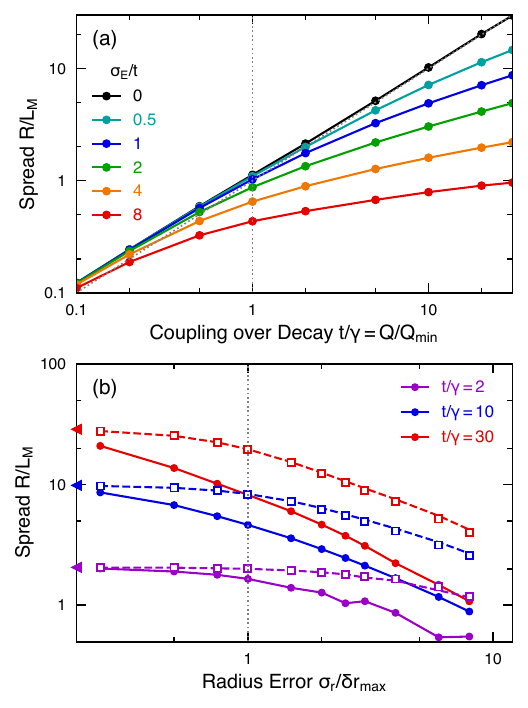}
\caption{Spreading of light from one center in the nearest-neighbor Slater--Koster model with the radiative decay rate $\gamma$ and Gaussian disorder, on a triangular lattice with periodic boundaries, averaged over 16 realizations. The lattice has $281\times281$ centers for $t/\gamma\ge2$ and $\sigma_E/t\le1$ in (a) and for $t/\gamma=10$ and 30 in (b), and $141\times141$ centers otherwise. $R$ is the root-mean-square distance of the time-integrated intensity from the excited center. (a) $R$ as a function of $t/\gamma=Q/Q_{\rm min}$ for several on-site disorders $\sigma_E/t$, with $t_\pi=0$. The dotted line is $R=(t/\gamma)L_{\rm M}$. (b) $R$ as a function of the radius error $\sigma_r/\delta r_{\rm max}$ for three values of $t/\gamma$, with the parameters of $9.43^\circ$ ($t_\pi/t_\sigma=0.074$). Solid lines with filled circles are a common change of the radii around each center, a scalar on-site disorder $\sigma_E=(\sigma_r/\delta r_{\rm max})t$. Open squares are errors independent from hole to hole, with the on-site and hopping blocks from the scaled response (Table~\ref{tab:holes}), and dashed lines are independent blocks with the same covariance. Triangles on the left axis mark the ordered lattice. The vertical dotted lines mark $t/\gamma=1$ and $\sigma_r=\delta r_{\rm max}$.}
\label{fig:disorder}
\end{figure}

The quality factors of the experiments lie below $Q_{\rm min}$ at small angles. The bandwidth calculated for the flat bands of Ref.~\onlinecite{Mao2021} at $2.65^\circ$, $9.1\times10^{-5}$~nm at 199.86~THz, gives $Q_{\rm min}=(3.7$--$4.9)\times10^7$, with $t$ estimated from the bandwidth (Appendix~\ref{app:slab}). The calculated $Q$ of the periodic structure lies two orders of magnitude below this value, and the measured $Q$ below threshold, about 940, lies more than four orders of magnitude below~\cite{Mao2021}. The lasers of this structure lase from a single unit cell at $2.65^\circ$, $4.41^\circ$, $6.01^\circ$, and $9.43^\circ$~\cite{Mao2021}. At $9.43^\circ$ the InGaAsP slab gives $Q_{\rm min}\approx930$, close to the measured $Q$ at $2.65^\circ$. A device at $9.43^\circ$ with losses similar to those at $2.65^\circ$ therefore lies near the crossover, while the radiative $Q$ alone would place it well above. The measured $Q$ of the devices at $9.43^\circ$ is not reported, and the single-cell lasing there is consistent with the criterion only if their losses are of that size. In the GaN slab at $6.01^\circ$, $Q_{\rm min}$ lies below the calculated $Q$ and above the $Q$ measured in Ref.~\onlinecite{Raun2023}. The losses of a fabricated structure thus move the crossover to larger angles. The measured linewidths below threshold also contain the absorption of the gain medium, which a passive calculation does not include. These comparisons estimate the passive coupling of the fabricated structures and are consistent with the experiments. Lasing from a single unit cell can also follow from the distribution of the pump and the gain, and the synchronized lasing of the arrays does not test the passive criterion directly. These comparisons do not test the lasing regime, which also depends on the distribution of the pump, the saturation of the gain, and the detuning of the centers.

\begin{table}
\caption{Change $\delta r_{\rm max}$ of the radii of the holes around one center that detunes this center by $t$ in the silicon slab. $dE_0/d(r/a)$ is the derivative of the on-site energy at $r=0.2424a$, from $r=0.2374a$ and $0.2474a$, in the dimensionless units of $E=(\omega a/c)^2$. $f_0$ is $E_0$ converted to $\omega a/2\pi c$, and $\delta r_{\rm max}=f/(2Q_{\rm min}|df_0/dr|)$. The length in nm is for the pair at a wavelength of $1.55~\mu$m ($a=509$~nm). At $6.01^\circ$ we take $df_0/dr$ of the two larger angles.}
\label{tab:tol}
\begin{ruledtabular}
\begin{tabular}{cccccc}
$\theta$ & $dE_0/d(r/a)$ & $f/|df_0/dr|$ & $Q_{\rm min}$ & \multicolumn{2}{c}{$\delta r_{\rm max}$} \\
 & & & & $(10^{-5}a)$ & (nm) \\
\hline
$9.43^\circ$ & 19.5 & $0.44a$ & 950 & 23 & 0.12 \\
$7.34^\circ$ & 19.3 & $0.43a$ & 3930 & 5.4 & 0.028 \\
$6.01^\circ$ & -- & -- & $1.7\times10^4$ & 1.3 & 0.006 \\
\end{tabular}
\end{ruledtabular}
\end{table}

The bandwidths calculated for the structure of Ref.~\onlinecite{Luan2023} follow an exponential law down to $2^\circ$ with a decay length of $1.84a$, close to the $1.8a$ of the uniform structure of Sec.~\ref{sec:law} (Appendix~\ref{app:slab}). They give $Q_{\rm min}\approx220$ at $9.43^\circ$, the angle of the arrays with synchronized phases, and $Q_{\rm min}$ above $10^3$ only below about $6.4^\circ$. The exponential law of the InGaAsP slab, extended from $6.01^\circ$ to $2.65^\circ$, gives a width of the pair ten times smaller than the calculated value of Ref.~\onlinecite{Mao2021}, and we use the reported value at $2.65^\circ$. The coefficients and the range of the law must thus be determined for each structure.

\subsection{Tolerance of the hole radius}\label{sec:tolerance}
A change of the radii of the holes around one center by $\delta r_{\rm max}\approx0.2a/Q_{\rm min}$ detunes that center from its neighbors by $t$, and this change decreases exponentially as the twist angle decreases. The derivative of the on-site energy $E_0$ with respect to the radius, a property of a single center given by the Wannier functions, depends little on the angle, while $t$ decreases exponentially (Table~\ref{tab:tol}). With $f_0$, the on-site energy converted to frequency, the detuning $|df_0/dr|\,\delta r$ equals $t=f/2Q_{\rm min}$ at $\delta r_{\rm max}=f/(2Q_{\rm min}|df_0/dr|)$. The ratio $f/|df_0/dr|$ is $0.43a$--$0.44a$ in both structures (Appendix~\ref{app:holes}). In the silicon slab $\delta r_{\rm max}$ is 0.12~nm at $9.43^\circ$ for the pair at a wavelength of $1.55~\mu$m and 0.028~nm at $7.34^\circ$, and with the derivative of the two larger angles 0.006~nm at $6.01^\circ$. A common change of all radii in the crystal shifts all centers together and does not detune them.

Errors that differ from hole to hole act on the model through the response of the Wannier Hamiltonian to each hole. We calculated the first-order change of the matrix elements between the Wannier functions of the uniform structure when the boundary of one hole moves~\cite{Johnson2002}. The sum over all holes is 14\%--25\% larger than the derivative of $E_0$ for a common change of all radii, and we scaled the response of each hole to finite differences of the levels in MPB (Appendix~\ref{app:holes}). The errors of independent holes average out, and the effective number of holes, the square of the sum of the responses divided by the sum of their squares, is about 15 in the uniform structure and about 9 in the silicon slab at $9.43^\circ$. The shift of $E_0$ for independent errors is smaller than for a common change by the square root of this number (Table~\ref{tab:holes}).

Fabrication disorder scatters and localizes light in photonic-crystal waveguides~\cite{Hughes2005,Garcia2017}, and it spreads the quality factors of photonic-crystal nanocavities~\cite{Taguchi2011,Minkov2013}. In calculations for a one-dimensional silicon moir\'e lattice with random strip widths, flat bands inside a gap remain localized under strong disorder, and flat bands that cross dispersive bands show a more complex dependence on the disorder, which includes Anderson localization~\cite{LiuQ2026}. In disordered one-dimensional bilayers the localization with a narrow band is recovered by a change of the distance between the layers~\cite{Trushin2026}. A simulation of the nearest-neighbor model with radiative decay and random errors shows how the disorder limits the propagation (Fig.~\ref{fig:disorder}). We averaged the time-integrated intensity over 16 realizations (Appendix~\ref{app:fullwave}). In the ordered lattice $R$ of Eq.~(\ref{eq:R}) grows as $(t/\gamma)L_{\rm M}$, and at the on-site disorder $\sigma_E=t$ as $(t/\gamma)^{1/2}$ between $t/\gamma=10$ and 30 [Fig.~\ref{fig:disorder}(a)]. We take the standard deviation $\sigma_r$ of the radius that halves $R$ as the tolerance for the propagation distance, while $\delta r_{\rm max}$ is the change that detunes one center by $t$. A common change of the radii around each center halves $R$ at $\sigma_r=0.91\delta r_{\rm max}$ for $t/\gamma=10$ and at $0.47\delta r_{\rm max}$ for 30 [Fig.~\ref{fig:disorder}(b), solid lines]. Errors independent from hole to hole, from the scaled response of the uniform structure, halve $R$ at $3.0\delta r_{\rm max}$ and $1.6\delta r_{\rm max}$ (squares). Errors correlated around each center thus keep at least half of the spread of the ordered lattice when the radius is uniform to about $(0.1$--$0.2)a/Q_{\rm min}$, and errors independent from hole to hole when the radius is uniform to about $(0.35$--$0.65)a/Q_{\rm min}$. The smaller values are for $t/\gamma=30$ and the larger values for 10. The halving of $R$ is a criterion for the distance, and a lattice with a shorter distance can still couple its centers.

For the silicon slab at $9.43^\circ$ we make the approximation of independent blocks with the bond disorder of the uniform structure (Appendix~\ref{app:holes}). Independent errors halve $R$ at $1.4\delta r_{\rm max}$ for $t/\gamma=30$, close to the value of 29 of the slab, and $1.4\delta r_{\rm max}$ is about 0.16~nm. This value is an estimate for this slab, this model of the disorder, and the halving of $R$. The decrease of these values with the angle is consistent with the larger sensitivity to fabrication defects of the synchronized lasing at smaller angles~\cite{Luan2023}.

\section{Conclusion}
The quality factor needed for a lattice of coupled cavities in a merged moir\'e photonic crystal, $Q_{\rm min}=f/2t$, increases exponentially as the twist angle decreases. Maximally localized Wannier functions of the calculated fields give the coupling $t$ and the $p_x$ and $p_y$ orbitals of an artificial atom at each moir\'e center, and reproduce, with no symmetry imposed, the Slater--Koster form required by the $C_{6v}$ symmetry of the structure. The hoppings calculated at three smaller angles agree with recorded predictions of the exponential law to within 2\%. With a loss equal at every center, light spreads over about $(t/\gamma)L_{\rm M}$ before it is lost, as full-wave calculations confirm. With the radiation of slabs of silicon and InGaAsP approximated by such a loss, the radiative $Q$ is estimated to exceed $Q_{\rm min}$ above about $5^\circ$. This estimate depends on the approximation, which we tested in the silicon slab at $9.43^\circ$ and $7.34^\circ$, where a loss that depends on the wave vector changes the spreading by at most 7\%, and on the numerical accuracy of $Q$. Quality factors of about $10^3$, measured below threshold, lie below $Q_{\rm min}$ at $2.65^\circ$ and $6^\circ$, consistent with the lasing from a single unit cell at $2.65^\circ$. A common change of the radii around a center by about $0.2a/Q_{\rm min}$ detunes that center from its neighbors by $t$, and this change also decreases exponentially.

\section*{Data availability}
The data that support the findings of this article are available from the authors upon reasonable request.

\begin{acknowledgments}
This work was supported by JSPS KAKENHI (Grant Nos.~JP25K01609, JP22H05473, and JP21H01019) and JST CREST (Grant No.~JPMJCR19T1).
\end{acknowledgments}

\appendix
\section{Wannier functions, crossing, and group velocity}\label{app:wannier}
\subsection*{Construction of the Wannier functions}
Wannier90 needs two inputs, the overlaps $M_{mn}(\bm k,\bm b)$ on the mesh and a starting $U(\bm k)$, and we compute both from the fields of MPB. MPB gives the periodic part $\bm u_{n\bm k}$ on a grid of $N_{\rm in}\times N_{\rm in}$ points along the moir\'e lattice vectors, which are at $60^\circ$. We use $H_z$ in the uniform structure and the three components of $\bm H$ on an $N_{\rm in}\times N_{\rm in}\times N_z$ grid in the slab, including the air layers. Each $\bm u_{n\bm k}$ is normalized to $\sum|\bm u_{n\bm k}|^2=1$ on the grid, and the inner products are sums over the grid points.

The six nearest neighbors on the mesh determine the spread. The vectors $\bm b$ are $\pm\bm b_1/L$, $\pm\bm b_2/L$, and $\pm(\bm b_1+\bm b_2)/L$, where $\bm b_1$ and $\bm b_2$ are the reciprocal moir\'e vectors at $120^\circ$. All six have the length $b=|\bm b_1|/L$, and the equal weights $w_b=1/(3b^2)$ satisfy $\sum_{\bm b}w_b b_\alpha b_\beta=\delta_{\alpha\beta}$. For $\bm k+\bm b$ outside the mesh we use $\bm u_{n,\bm k+\bm b}(\bm r)=e^{-i\bm G\cdot\bm r}\bm u_{n,\bm k+\bm b-\bm G}(\bm r)$, where the reciprocal lattice vector $\bm G$ brings $\bm k+\bm b$ back to the mesh. Wannier90 3.1.0 minimizes $\Omega$ for $J$ bands and $J$ Wannier functions with no disentanglement in the main construction. In Eq.~(\ref{eq:hr}) a vector $\bm R$ on the boundary of the Wigner--Seitz supercell has equivalent copies, and we divide $h_{ij}(\bm R)$ by their number when we interpolate the bands.

We start the minimization from two points, SCDM and the transport gauge. The SCDM starting point uses the fields at $\Gamma$. A QR decomposition with column pivoting of the $J\times N_{\rm in}^2$ matrix $u_{n\Gamma}(\bm r)$ selects $J$ grid points $\bm r_c$, and the unitary factor of $B_{nc}(\bm k)=H_{n\bm k}(\bm r_c)^*$ gives $U(\bm k)$. The SCDM starting point thus projects functions localized at the grid points $\bm r_c$, the columns of the density matrix, onto the $J$ bands. The projected position eigenfunctions of Ref.~\cite{Hamai2023} also project localized functions onto the bands, but they differ from SCDM in the functions, in the choice of position, and in their use. They are eigenfunctions of the position operator built from compactly supported orthonormal scaling functions, and the center of each function is chosen to maximize the norm of its projection onto the bands. The transport gauge transports the Bloch modes from $\Gamma$ along the two directions of the mesh by the discrete adiabatic transport of Ref.~\cite{Hamai2026}. Table~\ref{tab:wannier} compares the gauge-dependent part $\tilde\Omega$ of the spread. The transport gauge starts within 4\% of the final $\tilde\Omega$ in the uniform structure at $6.01^\circ$ and in the slab at $9.43^\circ$ and $7.34^\circ$, and 24\% above it in the uniform structure at $5.09^\circ$, and SCDM starts at 1.3 to 3.4 times the final value. Both starting points converge in 9 to 11 iterations, and the final values of $\Omega$ from the two starting points agree to five digits. Before the minimization the transport gauge gives $t_\sigma$ within $7\times10^{-5}$ of the final value in relative terms and SCDM within $5\times10^{-4}$. The minimization thus changes the hoppings little, and the two starting points give one final model. The minimization stops when the change of $\Omega$ has stayed below $10^{-8}a^2$ for five consecutive iterations.

\begin{table}
\caption{Spreads and checks of the Wannier functions. $\Omega_{\rm I}$ is the gauge-invariant part of the spread, and $\tilde\Omega=\Omega-\Omega_{\rm I}$ is given at the start of the minimization from SCDM and from the transport gauge (TG), and after the minimization from SCDM. $n_{\rm it}$ is the number of iterations from SCDM and from TG. $\delta f$ is the largest difference of the eigenvalues at $\bm k$ and $-\bm k$ on the mesh in $\omega a/2\pi c$.}
\label{tab:wannier}
\begin{tabular}{lcccccc}
\hline\hline
 & $\Omega_{\rm I}$ & \multicolumn{3}{c}{$\tilde\Omega$ ($10^{-3}a^2$)} & & \\
 & ($a^2$) & SCDM & TG & final & $n_{\rm it}$ & $\delta f$ \\
\hline
Uniform, $6.01^\circ$ & 4.925 & 4.76 & 2.40 & 2.35 & 10, 9 & $1.2\times10^{-7}$ \\
Uniform, $5.09^\circ$ & 6.085 & 4.17 & 3.92 & 3.15 & 10, 10 & $2.1\times10^{-7}$ \\
Slab, $9.43^\circ$ & 2.420 & 4.65 & 1.41 & 1.37 & 11, 9 & $1.0\times10^{-6}$ \\
Slab, $7.34^\circ$ & 2.639 & 1.63 & 0.99 & 0.98 & 10, 9 & $1.5\times10^{-6}$ \\
\hline\hline
\end{tabular}
\end{table}

A unitary transformation $V$ of the $J$ Wannier functions, common to all cells, changes the $J\times J$ block $T(\bm R)$ of the hoppings into $V^\dagger T(\bm R)V$ and leaves its eigenvalues unchanged.

\subsection*{Dependence on the mesh and on the subspace}
The hoppings change little with the mesh of wave vectors, while the spread grows with $L$ (Table~\ref{tab:mesh}). At $9.43^\circ$ the three meshes give $t_\sigma$ equal to four digits, with $t_\pi=1.888\times10^{-3}$ on all three, and $\Omega$ follows $\Omega_\infty-c/L^2$ with $\Omega_\infty=4.90a^2$, as expected for a finite-difference expression of the spread accurate to order $b^2$. At $5.09^\circ$ the magnitude of $t_\pi$ stays below $2\times10^{-5}$. Sub-meshes of the saved fields give the hoppings on coarser meshes with no new calculation of the fields, and the $3\times3$ points of the $6\times6$ mesh give $t_\sigma$ within 0.3\% of the $6\times6$ value at the four angles from $9.43^\circ$ to $5.09^\circ$ (Table~\ref{tab:acc}). At $4.41^\circ$ the $3\times3$ sub-mesh avoids the wave vectors at which the pair mixes and gives $t_\sigma$ within 0.02\% of the $6\times6$ value. On the $3\times3$ mesh the second neighbors at $\sqrt3L_{\rm M}$ lie on the boundary of the Wigner--Seitz supercell, and $t_\pi$ changes by 8\%--9\% at $9.43^\circ$ and $7.34^\circ$. The hoppings to second neighbors and $t_\pi$ at these angles thus require the $6\times6$ mesh. On the $2\times2$ mesh the nearest neighbors themselves lie on the boundary, and the block at $\bm R$ contains the hoppings to $\bm R$ and $-\bm R$.

\begin{table*}
\caption{Dependence on the mesh of $L\times L$ wave vectors in the uniform structure. At $9.43^\circ$, $t_\sigma$ and the spread $\Omega$ of the main construction. At $5.09^\circ$, $t_\sigma$ from the two modes of smallest $A$ and from the disentangled subspace of the three modes, the gauge-invariant spread $\Omega_{\rm I}$ of the disentangled subspace, the smallest singular value $s_{\rm min}$ of the overlap matrices between neighboring points for the two subspaces, and the largest weight $w_{\rm d}$ of the dispersive mode in the disentangled subspace.}
\label{tab:mesh}
\begin{ruledtabular}
\begin{tabular}{ccccccccc}
 & \multicolumn{2}{c}{$9.43^\circ$} & \multicolumn{6}{c}{$5.09^\circ$} \\
$L$ & $t_\sigma\ (10^{-3})$ & $\Omega\ (a^2)$ & $t_\sigma^{A}\ (10^{-3})$ & $t_\sigma^{\rm dis}\ (10^{-3})$ & $\Omega_{\rm I}^{\rm dis}\ (a^2)$ & $s_{\rm min}^{A}$ & $s_{\rm min}^{\rm dis}$ & $w_{\rm d}$ \\
\hline
6 & 25.556 & 4.674 & 1.357 & 1.360 & 5.31 & 0.981 & 0.988 & 0.9\% \\
9 & 25.555 & 4.799 & 1.361 & 1.360 & 5.35 & 0.976 & 0.995 & 2.0\% \\
12 & 25.555 & 4.844 & 1.357 & 1.360 & 5.37 & 0.925 & 0.997 & 12\% \\
\end{tabular}
\end{ruledtabular}
\end{table*}

At $9.43^\circ$ and $7.34^\circ$ the pair keeps its band indices on the whole mesh, and at $6.01^\circ$ and $5.09^\circ$ we select the pair from three modes saved at each $\bm k$. For the disentangled subspaces a rectangular matrix replaces $U(\bm k)$. With $N_{\rm o}$ modes at each $\bm k$ ($N_{\rm o}=3$ or 4) we select a two-dimensional subspace by the $N_{\rm o}\times2$ matrix $S(\bm k)$ with $S^\dagger S=I$, and the $2\times2$ unitary matrix $U(\bm k)$ rotates the Wannier functions inside this subspace. The matrix $A(\bm k)=S(\bm k)U(\bm k)$ satisfies $A^\dagger A=I$, and the Hamiltonian of the two orbitals is $h(\bm k)=A^\dagger(\bm k)\Lambda(\bm k)A(\bm k)$, where $\Lambda(\bm k)$ is the diagonal matrix of the eigenvalues $\lambda_{n\bm k}$ of the $N_{\rm o}$ modes. Equation~(\ref{eq:hr}) is the special case $N_{\rm o}=2$ with $S=I$.

The choice of the subspace changes $t_\sigma$ by at most 0.3\% at $5.09^\circ$. As a check of the main construction, we also constructed a smooth two-dimensional subspace from the three modes at $5.09^\circ$. The check differs from the main construction in the subspace and in the localization. We used the disentanglement of Wannier90~\cite{Souza2001}, which selects the subspace of minimum $\Omega_{\rm I}$, with the three modes in the outer window and no frozen window. Table~\ref{tab:mesh} compares the two subspaces on the three meshes. The overlaps of the disentangled subspace between neighboring points stay closer to unity, while those of the two modes of smallest $A$ are smallest at the crossings, where the disentangled subspace contains up to 12\% of the dispersive mode. The disentangled subspace gives $t_\pi=-1.2\times10^{-5}$ on all three meshes, and $t_\sigma$ differs from the values of the two modes of smallest $A$ by at most 0.3\%. Thus, the two choices of the subspace that we compared give Slater--Koster models at $5.09^\circ$ that agree within 0.3\%. In the disentangled subspace the transport gauge starts within $10^{-4}a^2$ of the minimum of $\Omega$ on all three meshes. For the two modes of smallest $A$ it starts $7\times10^{-4}a^2$ above the minimum at $L=6$ and $2.4\times10^{-2}a^2$ at $L=12$. The localization in Wannier90 after the disentanglement, started from the projection on the two modes of smallest $A$, stopped at $\Omega$ of order $10^2a^2$. Thus, we localized the Wannier functions from the transport gauge with our own Polak--Ribi\`ere conjugate-gradient minimization of $\Omega$, which stops when the change of $\Omega$ has stayed below $10^{-10}a^2$ for five consecutive iterations. SCDM in the disentangled subspace reaches the same minimum as the transport gauge.

At $4.41^\circ$ the two modes of smallest $A$ include another localized mode at 0.339 at some wave vectors and give $\Omega=108a^2$. Restricted to frequencies below 0.336, they give $\Omega=28a^2$ and $t_\sigma=5.79\times10^{-4}$, because the lower mode of the pair mixes with a dispersive band at 12 wave vectors and reaches $A=0.040$--0.048. The four modes nearest to the pair contain the pair and the dispersive modes near $\Gamma$ and K at every $\bm k$. Disentanglement from these four modes gives $\Omega_{\rm I}=5.79a^2$, a largest weight of the dispersive modes of $4\times10^{-4}$, $t_\sigma=5.05\times10^{-4}$, and $t_\pi=-1.1\times10^{-5}$. Two other estimates lie within 1.4\% of this value, one from the levels at $\Gamma$ and K with $t_\pi$ from the Wannier functions, and one from the $3\times3$ sub-mesh, which avoids the wave vectors where the pair mixes. We chose the resolution and the subspace after the first calculation at $4.41^\circ$, which gave a value 5.6\% above the prediction (Sec.~S1 of the Supplemental Material~\cite{SM}).

\subsection*{Symmetries and resolution}
The wave functions satisfy the symmetries of the structure to the numerical accuracy. Time-reversal symmetry requires equal eigenvalues at $\bm k$ and $-\bm k$, and the last column of Table~\ref{tab:wannier} shows how closely the selected pair satisfies this requirement. The largest difference is $1.5\times10^{-6}$ in the slab at $7.34^\circ$, which is 3.5\% of $t_\sigma$ in this unit, $4.3\times10^{-5}$, and at most 0.6\% in the other cases of the table. A block boundary of MPB next to the pair raised this difference to $1.2\times10^{-5}$ in an earlier calculation at $7.34^\circ$, which we discarded. The Slater--Koster form holds to the accuracy of Table~\ref{tab:acc}, where the standard deviation of the eigenvalues of $T(\bm R)$ over the six directions is at most $1.8\times10^{-5}$, between 0.07\% and 0.22\% of $t_\sigma$.

\begin{table}
\caption{Accuracy of the Wannier construction in the uniform structure. $\delta t_\sigma$ and $\delta t_\pi$ are the changes of the hoppings on the $3\times3$ sub-mesh relative to the $6\times6$ mesh, and $s_T$ is the standard deviation of the eigenvalues of $T(\bm R)$ over the six nearest-neighbor directions.}
\label{tab:acc}
\begin{ruledtabular}
\begin{tabular}{lcccc}
 & $9.43^\circ$ & $7.34^\circ$ & $6.01^\circ$ & $5.09^\circ$ \\
\hline
$\delta t_\sigma/t_\sigma$ & 0.12\% & 0.13\% & 0.06\% & 0.28\% \\
$\delta t_\pi/t_\pi$ & 9\% & 8\% & -- & -- \\
$s_T\ (10^{-6})$ & 18 & 11 & 6 & 3 \\
\end{tabular}
\end{ruledtabular}
\end{table}

The on-site block $h_{ij}(\bm 0)$ differs from a multiple of the unit matrix by $(2$--$5)\times10^{-4}$, a splitting that comes from the grid, and $E_0=\mathrm{Tr}\,h(\bm 0)/2$ is independent of it.

A fine grid is required at small angles, because the width of the pair decreases exponentially with the moir\'e period while the splitting of the doublets by the discretization varies irregularly with the grid (Sec.~S2 of the Supplemental Material~\cite{SM}). At $5.09^\circ$ the splitting at $32/a$ is comparable to the bandwidth. At $4.41^\circ$ the grid of $48/a$ splits the doublets at $\Gamma$ and K by as much as the width of the pair, while $(E_\Gamma-E_{\rm K})/4.5$ of the mean levels changes by 0.6\% between $48/a$ and $72/a$. We use $64/a$ at this angle, and at $3.89^\circ$ we use $80/a$, where the splitting is $4\times10^{-6}$ in $\omega a/2\pi c$. The value of $t_\sigma$ at $6.01^\circ$ changes by 0.4\% between $32/a$ and $48/a$, and thus the resolution has a small effect on the prediction of Sec.~\ref{sec:law}.

The extrapolation of the on-site energy was less accurate than that of the width of the pair. The line predicted a width of 0.008--0.010 in $(\omega a/c)^2$ at $5.09^\circ$, and the calculation gives 0.0085. A straight line in $1/L_{\rm M}^2$ predicted an on-site energy of 4.50--4.52, and the calculation gives 4.473.

\subsection*{Accuracy of the hopping and of the predictions}
The ratio of the calculated width to $t_\sigma$ is 6.2, 6.1, and 5.9 at $9.43^\circ$, $7.34^\circ$, and $6.01^\circ$ at resolution $32/a$, and 6.3 at $5.09^\circ$ at resolution $48/a$, in agreement with the model. The width decreases from $5.8\times10^{-3}$ at $9.43^\circ$ to $8\times10^{-4}$ at $6.01^\circ$ in units of $\omega a/2\pi c$. Figure~\ref{fig:bands}(e) compares the pair at $6.01^\circ$ with the bands of the model, with the parameters calculated on the grid of these bands, $32/a$. The model differs from the calculated bands by at most 2.8\% of the width, and by 4.5\% and 2.3\% at $9.43^\circ$ and $7.34^\circ$.

The residuals of the fits are below 1\%, and the 95\% prediction intervals of the lines are $\pm13\%$, $\pm5.8\%$, and $\pm4.1\%$ at $5.09^\circ$, $4.41^\circ$, and $3.89^\circ$. The intervals assume independent residuals of equal variance in $\ln t_\sigma$ about the least-squares line through the points used for each prediction, and they reflect only the scatter of these points. The resolution changes $t_\sigma$ by 0.4\% between $32/a$ and $48/a$ at $6.01^\circ$ and by 0.2\% between $64/a$ and $80/a$ at $3.89^\circ$, and the choice of the subspace changes $t_\sigma$ by 0.3\% at $5.09^\circ$ and by 0.9\% at $3.89^\circ$ (Sec.~S1 of the Supplemental Material~\cite{SM}). The value of $t_\sigma$ from a direct fit of the levels at $\Gamma$, M, and K differs from the Wannier value by 3\% at $5.09^\circ$.

\subsection*{Decay length of the hopping}
The gap below the pair decreases from 0.014 at $9.43^\circ$ to 0.0034 at $6.01^\circ$ in $\omega a/2\pi c$, while the slope of the hopping stays constant. Between the centers the two lattices are locally shifted relative to each other, and the untwisted structure with any shift has propagating modes at the frequency of the pair. We calculated the complex bands of this structure at 13 shifts along the line between two centers, and the imaginary part of the wave vector vanishes at all shifts. The Wannier functions themselves decay with a length comparable to the decay length of the hopping. At $6.01^\circ$ and $5.09^\circ$ the ring average of $|w|^2$ at a distance $\rho$ from the center decreases as $e^{-2\rho/\xi}$ with $\xi=1.3a$--$1.5a$. An overlap of two such tails would decrease as $e^{-d/\xi}$, faster than the hopping. In a sector of $\pm10^\circ$ toward a neighbor the amplitude decays at 0.59--0.69$/a$ at these angles, closer to the slope of $0.563/a$ of the hopping, and the remaining difference of 5\%--23\% is not explained.

\subsection*{Group velocity at K}
\begin{figure}
\includegraphics[width=\columnwidth]{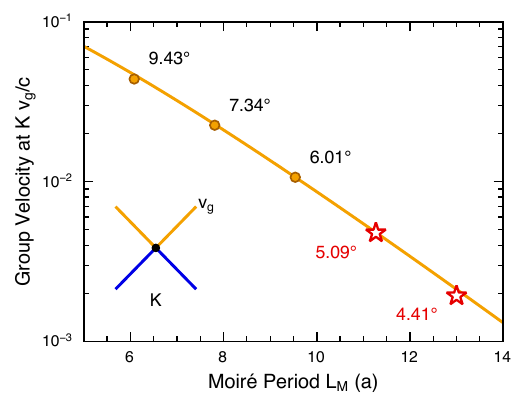}
\caption{Group velocity of the Dirac cone at K calculated with MPB, as a function of the moir\'e period. Filled circles show the three angles of the line in Fig.~\ref{fig:law}, and the stars show $5.09^\circ$ and $4.41^\circ$, calculated after the predictions were recorded. The line is the law from the three angles with $t_\pi=0$ and with $E_0$ extrapolated linearly in $L_{\rm M}$. The inset illustrates the Dirac cone at K with the slope $v_{\rm g}$.}
\label{fig:groupvel}
\end{figure}

The law for the hopping gives the group velocity of light at K. The two orbitals are degenerate at K, and near K the Slater--Koster model gives a Dirac cone with the slope $dE/dq=\tfrac{3\sqrt{3}}{4}(t_\sigma-t_\pi)L_{\rm M}$, where $q$ is the distance from K. The group velocity at K is thus $v_{\rm g}/c=\tfrac{3\sqrt{3}}{8}(t_\sigma-t_\pi)L_{\rm M}/\sqrt{E_{\rm K}}$, with the dimensionless $E_{\rm K}$ and with $L_{\rm M}$ in units of $a$. We calculated the bands with MPB at K and at 12 points within $0.04|\mathrm{K}|$ of K, at the resolutions of the Wannier calculations, and at $4.41^\circ$ also at 12 points at $0.06|\mathrm{K}|$ and $0.10|\mathrm{K}|$. The grid shifts the Dirac point from K by up to $0.025|\mathrm{K}|$ at the angles from $9.43^\circ$ to $5.09^\circ$ and by $0.043|\mathrm{K}|$ at $4.41^\circ$, and we fitted a cone with a shifted apex to the splitting of the pair. Figure~\ref{fig:groupvel} shows the group velocity. The calculated values agree with the Wannier model to within 0.4\% from $9.43^\circ$ to $5.09^\circ$. The line in Fig.~\ref{fig:groupvel} takes $t_\pi=0$ and lies 6\% above the value at $9.43^\circ$, where $t_\pi/t_\sigma=0.07$. The group velocity at K decreases from $c/23$ at $9.43^\circ$ to $c/209$ at $5.09^\circ$.

We recorded the group velocity given by the law before calculating the bands at $5.09^\circ$ and $4.41^\circ$ (Supplemental Material~\cite{SM}). At $5.09^\circ$ the recorded value is $4.81\times10^{-3}$ and the calculation gives $4.78\times10^{-3}$. We corrected the fit of the cone for the shift of the Dirac point by the grid after this calculation, at all four angles, and the fit recorded with the prediction gives a value 18\% lower. At $4.41^\circ$ the recorded value is $2.07\times10^{-3}$. The bands at $64/a$ give $1.93\times10^{-3}$, 7\% below the prediction, while the Wannier model gives $2.075\times10^{-3}$, which agrees with the prediction to 0.2\%. At this angle the splitting of the doublet at K by the grid, $8.4\times10^{-6}$ in $\omega a/2\pi c$, is close to the splitting of the cone at $0.04|\mathrm{K}|$ from K and half of that at $0.10|\mathrm{K}|$, and the direct value is accurate to a few percent.

\subsection*{Crossing with a dispersive band}
\begin{figure*}
\includegraphics[width=\textwidth]{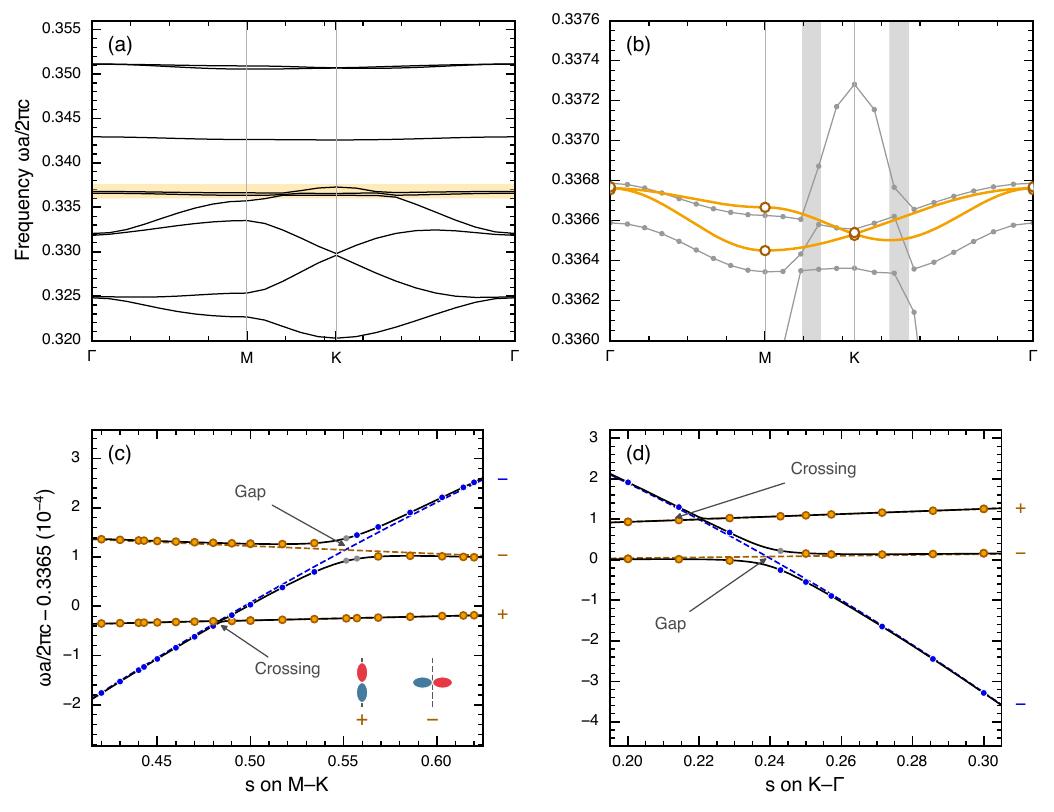}
\caption{Bands at $5.09^\circ$. (a) Bands around the pair at resolution $32/a$. The shaded region is enlarged in (b). (b) Bands at resolution $32/a$ (gray), levels at $\Gamma$, M, and K at $48/a$ (open circles), and the Slater--Koster model (gold). The gray shaded regions mark the ranges of (c) and (d). (c), (d) Crossings at $48/a$ on the lines from M to K and from K to $\Gamma$, with the wave vector $\mathrm{M}+s(\mathrm{K}-\mathrm{M})$ and $\mathrm{K}+s(\Gamma-\mathrm{K})$. Gold and blue points are modes with $A<0.06$ and $A>0.15$, and gray points lie between. Solid lines are the eigenvalues of the three-level model, and dashed lines its diagonal elements. The signs are the mirror parities of the diagonal levels. The arrows mark the gap between modes of equal parity and the crossing of modes of opposite parity. The inset in (c) shows an orbital along a mirror line, which keeps its sign ($+$), and one across it, which changes sign ($-$).}
\label{fig:crossing}
\end{figure*}

At $5.09^\circ$ a dispersive band crosses the flat pair, and we construct the two-orbital model from the two most localized modes at each wave vector. Figure~\ref{fig:crossing}(a) shows the dispersive band rising through the pair from 0.332 at $\Gamma$ to 0.337 at K. The localized modes and the dispersive mode differ in the area fraction $A$ defined in Sec.~\ref{sec:wannier}, and at each $\bm k$ we take the two modes of smallest $A$ as the most localized modes. Figure~\ref{fig:crossing}(b) compares the levels of the pair with the Slater--Koster model from the Wannier functions of these two modes. Near the crossings the subspace of the two modes changes less smoothly with $\bm k$, and a smooth subspace from disentanglement gives $t_\sigma$ within 0.3\% of the value of the two modes. The two-orbital model thus gives the levels of the localized orbitals before their hybridization with the dispersive band, as the three-level fit below confirms. Near the crossings the eigenmodes are mixtures of the three modes, and a three-level model with the dispersive band gives these eigenmodes. The mirror parity determines which of the two couplings in the three-level model opens a gap.

The dispersive band opens a gap with one mode of the pair and crosses the other mode. We calculated the bands on fine meshes around the crossings at $48/a$ and fitted a three-level model to them. In the model the dispersive level is quadratic and the two localized levels are linear in the wave vector, and the couplings between the dispersive level and each localized level are constant. We fit the localized levels as independent straight lines and compare them afterward with the Slater--Koster model. The fitted lines agree with the levels of the model to $1.4\times10^{-6}$ on the line from M to K and to $3.3\times10^{-6}$ on the line from K to $\Gamma$ in $\omega a/2\pi c$, which is within 7\% of $t_\sigma$. Thus, the Slater--Koster model gives the levels of the localized orbitals through the crossings.

On the line from M to K the gap with the upper mode is $4.6\times10^{-5}$ in $\omega a/2\pi c$, and the gap with the lower mode is below $4\times10^{-6}$, as shown in Fig.~\ref{fig:crossing}(c). On the line from K to $\Gamma$ the gap with the lower mode is $4.3\times10^{-5}$, and the gap with the upper mode is below $5\times10^{-6}$, as shown in Fig.~\ref{fig:crossing}(d). The larger gaps are comparable to $t_\sigma$, which corresponds to $5.1\times10^{-5}$ in $\omega a/2\pi c$. The mirror symmetry of each line explains the dependence on the mode. We calculated the parity of the three modes on both sides of the crossings at resolution $32/a$. The parity is that of the in-plane mirror that maps each line onto itself, with the mirror plane perpendicular to the layer. The dispersive band has the parity of the upper mode on the line from M to K and the parity of the lower mode on the line from K to $\Gamma$. Thus, the dispersive band opens a gap only with the mode of equal parity. The mirror symmetry of a line couples only modes of equal parity on that line, and thus the rule holds at any twist angle where a dispersive band crosses the pair on a mirror line.

\section{Coupling and radiation of the slabs}\label{app:slab}\label{app:q}
\subsection*{Selection of the slab modes}
The value of $\varepsilon=12.1$ follows from the refractive index of silicon, 3.4757 at a wavelength of $1.55~\mu$m and 293~K~\cite{Li1980}. At $9.43^\circ$ the two modes of the pair have $A=0.076$--0.083, and 94--95\% of the electric energy is inside the slab.

In the slab, modes of the air layers of the supercell share the frequency range of the pair, and we select the pair by its localization at the moir\'e center. At each $\bm k$ we take the modes within $\pm0.003$ of the frequency of the pair, 0.3284 at $9.43^\circ$ and 0.3249 at $7.34^\circ$. We normalize the periodic part $\bm u_m$ of each of these modes over the cell and form the matrix $O_{mn}=\sum_{\bm r\in C}\bm u_m^*(\bm r)\cdot\bm u_n(\bm r)$, where $C$ is the set of grid points in a cylinder of radius $3a$ around the moir\'e center through the whole height of the supercell. We keep the two eigenvectors of $O$ with the largest eigenvalues and diagonalize $\lambda$ in the subspace that they span. The two largest eigenvalues, the fractions of the field inside the cylinder, are at least 0.988, and the third is at most 0.83. At $6.01^\circ$ the slab enters only through the levels at $\Gamma$ and K, and we identify the pair there by the fraction of the field inside the cylinder.

\subsection*{Extraction and uncertainty of the hopping}
In the slab the discretization splits the doublets at $\Gamma$ and K by up to 0.0074 in $(\omega a/c)^2$, a value larger than $t_\sigma$ at all three angles. The splitting varies irregularly with the in-plane grid and is nearly equal at $\Gamma$ and K (Sec.~S3 of the Supplemental Material~\cite{SM}). The mean of each doublet removes a symmetric splitting, and the difference of the mean levels at $\Gamma$ and K removes a shift common to $\Gamma$ and K. The difference has a standard deviation of 0.6\%, 0.6\%, and 3.1\% over the grids at $9.43^\circ$, $7.34^\circ$, and $6.01^\circ$, as in Table~\ref{tab:slab}, although at $6.01^\circ$ the difference of $4.3\times10^{-5}$ is smaller than the splitting.

The levels depend on the height of the supercell, because the pair mixes with the folded modes of the air layer. We calculated heights of $5a$, $6a$, and $8a$ at the three angles, and Table~\ref{tab:height} lists the change of $t_\sigma+t_\pi$ relative to the height of $4a$. We exclude the two remaining cases, $6a$ at $7.34^\circ$ and $8a$ at $6.01^\circ$. In these cases a mode of the air layer lies within $3\times10^{-4}$ in $\omega a/2\pi c$ of the doublet at K, and the splitting of this doublet differs from that at $\Gamma$. Most of the shift with the height is common to $\Gamma$ and K and cancels in the difference. The remaining change has no common sign and does not decrease with the height, and we take the largest change, 12\%, as the systematic uncertainty at all three angles. This change is the largest among the heights that we calculated and not a bound on the error, and the in-plane grid changes the value by 0.6\%--3\%. The stability of a fit of $Q$ against its window does not test the spatial discretization. The slope of $\ln(t_\sigma+t_\pi)$ is $-0.837/a$ between $9.43^\circ$ and $7.34^\circ$ and $-0.856/a$ between $7.34^\circ$ and $6.01^\circ$, for a fixed resolution along $z$. Changing the three values independently by $\pm12\%$ gives slopes of the three-point fit corresponding to decay lengths from $1.09a$ to $1.29a$.

\begin{table}
\caption{Change of $t_\sigma+t_\pi$ in the silicon slab with the height of the supercell, relative to the height of $4a$. At $9.43^\circ$ the value at $4a$ is $4.49\times10^{-3}$ in $(\omega a/c)^2$. The excluded cases have a mode of the air layer next to the doublet at K.}
\label{tab:height}
\begin{ruledtabular}
\begin{tabular}{cccc}
Height & $9.43^\circ$ & $7.34^\circ$ & $6.01^\circ$ \\
\hline
$5a$ & $-4.0\%$ & $-0.6\%$ & $-10.0\%$ \\
$6a$ & $-9.1\%$ & excluded & $-11.7\%$ \\
$8a$ & $-2.7\%$ & $+10.1\%$ & excluded \\
\end{tabular}
\end{ruledtabular}
\end{table}

The levels in Meep give an independent check of the hopping. Discretization splits the four modes into two groups, each with one level at $\Gamma$ and one at M, and Table~\ref{tab:meep} lists the differences $\delta_1$ and $\delta_2$ between $\Gamma$ and M in the two groups. For small $t_\pi$ the model gives $6t_\sigma$ and $2t_\sigma$. At $6.01^\circ$ the separation $s$ of the groups decreases with the resolution, and at $43.8/a$ it is only 14 times the hopping, and the two orbitals can mix between the groups. The sum of the two differences equals the sum of the two levels at $\Gamma$ minus the sum of the two levels at M. Each of these sums is the trace over the two modes at one wave vector, and it does not change when the two orbitals mix at that wave vector. The model gives $8(t_\sigma+t_\pi)$ for this quantity, and Table~\ref{tab:meep} compares the two. The sum in Meep lies 1\%--3\% below the model at $9.43^\circ$ and $7.34^\circ$ and 10\%--23\% below it at $6.01^\circ$. Supercells of height $5a$ and $6a$ lower $t_\sigma+t_\pi$ at $6.01^\circ$ by 10\% and 12\% (Table~\ref{tab:height}), and the open cell of Meep has no periodically repeated air layers.

\subsection*{Slabs of the experiments}
For the structures of other groups we estimate $t$ from the reported width $W$ of the flat bands, between $W/6$, the width of the pair, and $W/4.5$, the width of the upper band for $t_\pi=0$. We calculated the slabs of the experiments with the selection of the pair used for the silicon slab, at supercell heights of $4a$ and $5a$ (Sec.~S3 of the Supplemental Material~\cite{SM}). To first order in $t/f$ the nearest-neighbor model gives $t_\sigma+t_\pi=(\Sigma_\Gamma-\Sigma_{\rm M})/8$ in frequency, with $\Sigma$ the sum of the two levels, and places the doublet at K at $f_0-1.5t$ with $f_0=(\Sigma_\Gamma+3\Sigma_{\rm M})/8$. For the InGaAsP slab, the GaN slab at $6.01^\circ$, and the structure of Ref.~\onlinecite{Luan2023}, the mean level at K agrees with this value within $0.15t$. The GaN slab at $9.43^\circ$ has no localized pair at M, and at $7.34^\circ$ the mean level at K lies $0.75t$ above the model, and the levels at this angle do not follow the nearest-neighbor model. For the structure of Ref.~\onlinecite{Luan2023} at $9.43^\circ$ the calculation gives a width of the pair of 2.6~THz, compared with about 2~THz reported for that structure, where the pair is less localized.

The membrane of Ref.~\onlinecite{Raun2023} is GaN with $\varepsilon=6.25$, $r=0.2424a$, and a thickness of $1.212a$. At $9.43^\circ$ the pair mixes with dispersive bands at M, where no mode has $A$ below 0.14. At $7.34^\circ$ the pair is localized at $\Gamma$, M, and K, while the levels at $\Gamma$ and M still deviate from the nearest-neighbor model. At $6.01^\circ$ the levels agree with the model to 12\%, and the wavelength at $\Gamma$ is 448~nm for $a=165$~nm, matching the flat bands calculated in Ref.~\onlinecite{Raun2023} at 447 and 448~nm.

The InGaAsP structure of Ref.~\onlinecite{Luan2023}, with smaller holes, has larger hoppings. We read its bandwidths from Fig.~S4 of its supplementary information, and at eight commensurate angles from $9.43^\circ$ to $2.00^\circ$ they follow $\ln W\propto-L_{\rm M}/1.84a$ with residuals below 0.16. The pair at $9.43^\circ$ is less localized in the structure of Ref.~\onlinecite{Luan2023}, and $t=W/6$ there is an estimate. The reading error of a width is about $\pm4\%$. Section~S3 of the Supplemental Material gives the digitization and the values.

\subsection*{Radiative decay rates and numerical checks}
Photonic-crystal surface-emitting lasers use the radiation of guided resonances as their output, with lasing at the $\Gamma$ point of the folded bands~\cite{Imada1999}, and the symmetry of the holes controls the radiation~\cite{Hirose2014,Ishizaki2019}. We calculated $Q$ with Meep in a cell with perfectly matched layers along $z$ and fitted the decaying fields with the method of estimation of signal parameters via rotational invariance techniques (ESPRIT)~\cite{Roy1989}. Table~\ref{tab:meep} lists the range and the mean of $Q$ of the four modes at $\Gamma$ and M in the silicon slab. The values of $Q$ have not converged with the resolution at $9.43^\circ$ and $6.01^\circ$. A numerical instability grows late in the record at $7.34^\circ$, $6.01^\circ$, and $5.09^\circ$, and we removed the growing poles before the fit (Sec.~S4 of the Supplemental Material~\cite{SM}). With an absorber of thickness $4a$ in place of the perfectly matched layer the fields at $6.01^\circ$ and $5.09^\circ$ do not grow, and the frequencies and $Q$ depend little on the length of the record and on the order of the fit. The mean $Q$ is then 13\% above that with the perfectly matched layer at $6.01^\circ$ and $29/a$, 15\% above at $35/a$, and 6\% below at $5.09^\circ$ and $29.1/a$. At $5.09^\circ$ the records with the perfectly matched layer grow from about 3500 on, and fits that end before the growth agree to within 1\% in the frequencies and $Q$ (Sec.~S4). The values of $t/\gamma$ from a longer fit depend on the order, 1.07--1.19 at $29.1/a$ and 1.10--1.13 at $34.4/a$.

At $5.09^\circ$ the calculations at $29.1/a$ and $34.4/a$ give $t=2.4\times10^{-6}$ and $2.5\times10^{-6}$ and mean quality factors of $7.0\times10^4$ and $7.4\times10^4$, and they agree to within 5\% in the mean $Q$ and in the mean decay rate and to within 2\% in $t$. The $Q$ of the single modes lies between $5.8\times10^4$ and $8.2\times10^4$ at $29.1/a$ and between $4.8\times10^4$ and $10.2\times10^4$ at $34.4/a$. With the absorber at $29.1/a$, $t=2.5\times10^{-6}$ and the mean $Q$ is $6.6\times10^4$. The ratio $t/\gamma$ is 1.07 with the mean $Q$ and 1.05 with the mean decay rate at $29.1/a$, 1.13 and 1.02 at $34.4/a$, and 1.04 and 1.02 with the absorber. A line through $6.01^\circ$ and $5.09^\circ$ reaches $t=\gamma$ at $5.0^\circ$--$5.1^\circ$ for $t/\gamma=2.4$--4.2 at $6.01^\circ$. The records with the perfectly matched layer become unstable, and the stable record with the absorber gives 1.02--1.04. A change of 50\% in $Q$ or of 20\% in $t$ at $5.09^\circ$ moves the crossover by about $0.3^\circ$, and the $Q$ of the single modes is less certain than their mean. The angle depends on the thickness of the slab by $0.6^\circ$ among $h=0.4a$, $0.5a$, and $0.6a$, where the lines through the two angles $9.43^\circ$ and $7.34^\circ$ reach $t=\gamma$ at $4.7^\circ$, $5.3^\circ$, and $5.0^\circ$, while $Q_{\rm min}$ changes by less than 10\% and the radiative $Q$ increases with $h$.

\begin{table*}
\caption{Quality factors and levels of the silicon slab in Meep. $Q$ is given as the range and the mean of the four modes at $\Gamma$ and M. The discretization splits the four modes into two groups, each with one level at $\Gamma$ and one at M. $\delta_1$ and $\delta_2$ are the differences between $\Gamma$ and M in the two groups, and $s$ is the separation of the groups. $\Sigma_\Gamma-\Sigma_{\rm M}=\delta_1+\delta_2$ is the sum of the two levels at $\Gamma$ minus that at M, and $8\Delta f$ is the value of the nearest-neighbor model with $\Delta f$ of Table~\ref{tab:slab}, both in $\omega a/2\pi c$.}
\label{tab:meep}
\begin{ruledtabular}
\begin{tabular}{ccccccccc}
$\theta$ & Resolution & $Q$ range & Mean $Q$ & $\delta_1$, $\delta_2$ & $s$ & $\Sigma_\Gamma-\Sigma_{\rm M}$ & $8\Delta f$ & Difference \\
 & & $(10^4)$ & $(10^4)$ & $(10^{-5})$ & $(10^{-5})$ & $(10^{-5})$ & $(10^{-5})$ & \\
\hline
$9.43^\circ$ & $27/a$ & 2.5--3.0 & 2.7 & -- & -- & 134 & 139 & $-3\%$ \\
$7.34^\circ$ & $29/a$ & 2.9--3.8 & 3.4 & 24.6, 8.0 & -- & 32.6 & 33.0 & $-1\%$ \\
$6.01^\circ$ & $29/a$ & 2.8--5.3 & 4.0 & 5.5, 1.1 & 80 & 6.6 & 7.6 & $-13\%$ \\
 & $35/a$ & 5.0--7.1 & 6.2 & 5.3, 1.2 & 28 & 6.5 & 7.6 & $-14\%$ \\
 & $43.8/a$ & 4.5--6.4 & 5.4 & 4.2, 1.6 & 13 & 5.8 & 7.6 & $-23\%$ \\
 & $29/a$\footnotemark[1] & 3.4--5.7 & 4.5 & 5.6, 1.2 & 75 & 6.8 & 7.6 & $-10\%$ \\
 & $35/a$\footnotemark[1] & 6.8--7.5 & 7.1 & 5.4, 1.2 & 28 & 6.6 & 7.6 & $-13\%$ \\
$5.09^\circ$ & $29.1/a$ & 5.8--8.2 & 7.0 & 1.1, 0.9 & 11 & 1.9 & -- & -- \\
 & $34.4/a$ & 4.8--10.2 & 7.4 & 1.5, 0.4 & 25 & 2.0 & -- & -- \\
 & $29.1/a$\footnotemark[1] & 5.5--7.6 & 6.6 & 1.1, 0.9 & 11 & 2.0 & -- & -- \\
\end{tabular}
\end{ruledtabular}
\footnotetext[1]{With an absorber of thickness $4a$ in place of the perfectly matched layer, and a record of length 12000.}
\end{table*}

\subsection*{Wave-vector-dependent loss}
We describe the loss by an anti-Hermitian part $-iG(\bm k)$ of the Bloch Hamiltonian of the $p_x$ and $p_y$ orbitals, with $G(\bm k)=g_0I+g_\Delta\sigma_z+\sum_{\bm d}e^{i\bm k\cdot\bm d}[g_\sigma\hat{\bm d}\hat{\bm d}^T+g_\pi(I-\hat{\bm d}\hat{\bm d}^T)]$ over the six neighbors $\bm d$, and to first order the rate of a mode is the expectation value of $G(\bm k)$. The term $g_\Delta\sigma_z$ allows for the Cartesian grid of Meep, which splits the doublet at $\Gamma$. Section~S4 of the Supplemental Material lists the modes at eight wave vectors. The cell of Meep is the rectangle spanned by $\bm L_1$ and $2\bm L_2-\bm L_1$, which holds two moir\'e cells, and the phase between two points separated by $\bm L_2$ separates the modes at $\bm k$ from those at $\bm k+\bm b_1+\bm b_2/2$. The sum of the two rates at each wave vector is the trace of $G(\bm k)$, $2g_0+(g_\sigma+g_\pi)\sum_{\bm d}\cos(\bm k\cdot\bm d)$, which is independent of how the two orbitals mix. At $9.43^\circ$ and $7.34^\circ$ we calculated the pair at eight wave vectors, and a fit of the sums gives $g_\sigma+g_\pi=(-1.3\pm1.7)\%$ and $(-1.9\pm0.7)\%$ of $g_0$ at $9.43^\circ$ and $7.34^\circ$. The decay rates of the 16 modes lie between $-15\%$ and $+27\%$ of their mean at $9.43^\circ$ and between $-11\%$ and $+17\%$ at $7.34^\circ$, and the mean differs from the mean at $\Gamma$ and M by $+5\%$ and $-2\%$. The sums leave $g_\sigma-g_\pi$ open, and the frequencies fix the eigenvectors. The nearest-neighbor model with an on-site term $\Delta\sigma_z$ reproduces the 16 frequencies to within $0.14t$ at $9.43^\circ$ and $0.21t$ at $7.34^\circ$. A fit of the 16 rates with its eigenvectors gives $g_\sigma=(2.1\pm1.1)\%$ and $(-1.6\pm0.5)\%$, $g_\pi=(-3.4\pm1.1)\%$ and $(-0.3\pm0.5)\%$, and $g_\Delta=(-4.6\pm2.2)\%$ and $(-6.2\pm0.8)\%$ of $g_0$ at the two angles, with residuals of 7\% and 3\% of $g_0$. The couplings between neighboring centers are thus a few percent of the rate of each center. The smallest eigenvalue of $G(\bm k)$ over the Brillouin zone is $0.87g_0$ and $0.88g_0$, and the loss stays positive. In the nearest-neighbor model with this loss, $R$ differs by at most 7\% from $R$ with a uniform loss for $t/\gamma$ from 2 to 30, and the dissipative coupling between neighbors thus changes the spreading by a few percent at these angles.

The sums of the two decay rates at several wave vectors test the approximation of an equal loss. At $5.09^\circ$ and $29.1/a$ the sum at $\Gamma$, M, K, the midpoint of $\Gamma$K, and the two points $(\tfrac14,0)$ and $(\tfrac14,\tfrac12)$ lies within 8\% of its mean, and the mean is 1\% above that of $\Gamma$ and M. At $6.01^\circ$ and $28.9/a$ the sum at $\Gamma$ lies 25\%--32\% above those at the seven other wave vectors of Sec.~S4, which agree to within 2.5\%, and the mean of the eight is 10\% below that of $\Gamma$ and M. At both angles the discretization splits the doublets by more than 40 times $t$, the levels do not determine the eigenvectors, and we do not give a loss matrix $G(\bm k)$.

\begin{table*}
\caption{Quality factor needed for a lattice of coupled cavities, $Q_{\rm min}=f/2t\propto e^{L_{\rm M}/\xi}$. $\xi$ is the decay length of $Q_{\rm min}$ from a fit of $\ln Q_{\rm min}$ linear in $L_{\rm M}$, $Q_{\rm min}(9.43^\circ)$ the value at $9.43^\circ$ from the fit, and $\theta_3$, $\theta_4$, $\theta_5$ the twist angles at which $Q_{\rm min}$ reaches $10^3$, $10^4$, and $10^5$. Uniform layer: Table~\ref{tab:sk}, $9.43^\circ$ to $3.89^\circ$. Silicon slab: Table~\ref{tab:slab}. InGaAsP slab with the holes of Ref.~\onlinecite{Mao2021}: levels at $\Gamma$ and M at $9.43^\circ$, $7.34^\circ$, and $6.01^\circ$. Structure of Ref.~\onlinecite{Luan2023}: bandwidths read from Fig.~S4 of its supplementary information from $9.43^\circ$ to $2.00^\circ$, with $t$ between $W/6$ and $W/4.5$. The angles beyond the calculated ones are extrapolations of a law determined at a few angles of each structure.}
\label{tab:design}
\begin{ruledtabular}
\begin{tabular}{lcccccccc}
Structure & $\varepsilon$ & $r/a$ & $h/a$ & $\xi/a$ & $Q_{\rm min}(9.43^\circ)$ & $\theta_3$ & $\theta_4$ & $\theta_5$ \\
\hline
Uniform layer & 6.25 & 0.2424 & -- & 1.76 & 174 & $6.3^\circ$ & $4.3^\circ$ & $3.3^\circ$ \\
Silicon slab & 12.1 & 0.2424 & 0.5 & 1.20 & 942 & $9.3^\circ$ & $6.4^\circ$ & $4.9^\circ$ \\
InGaAsP slab & 11.9 & 0.24 & 0.42 & 1.21 & 917 & $9.3^\circ$ & $6.4^\circ$ & $4.9^\circ$ \\
Ref.~\onlinecite{Luan2023} & 11.9 & 0.185 & 0.4 & 1.84 & 213 & $6.4^\circ$ & $4.4^\circ$ & $3.3^\circ$ \\
\end{tabular}
\end{ruledtabular}
\end{table*}

\subsection*{Sensitivity near the crossover}
The sensitivity of $R$ to the part of the loss that the sums leave open follows from the loss matrix $G(\bm k)$ of the preceding subsection with $g_\Delta=0$, because $C_{6v}$ makes the on-site part a multiple of the unit matrix. With $g_\sigma=-g_\pi=dg_0/2$ the trace is constant, the two rates are equal at $\Gamma$ and K, and at M they are $(1\pm2d)g_0$. We diagonalized $H(\bm k)-iG(\bm k)$ at each $\bm k$ and integrated the intensity over time on a $96\times96$ lattice, for $t_\pi=0$. For $|d|=0.065$, 0.08, and 0.15, $R$ lies between 0.98 and 1.05, 0.98 and 1.06, and 0.99 and 1.15 of $R$ with a uniform loss for $t/\gamma$ from 0.5 to 5. With the fitted $g_\sigma+g_\pi=-3.2\%$ of $g_0$ the range at $t/\gamma=1$ and 2 is 0.99--1.16. For $|d|=0.4$, near the limit $|d|=0.5$ of a positive loss, $R$ is 1.5--2.0 times as large. The half difference of the two rates at M relative to their mean is 13\% with the perfectly matched layer at $29.1/a$, 16\% with the absorber, and 30\% at $34.4/a$, and the half difference at $\Gamma$ is 11\%, 11\%, and 31\%. A difference $d$ that gives the whole difference at M has $|d|=0.064$, 0.078, and 0.152. This assignment is a conditional estimate and does not bound the physical $d$, because the difference at $\Gamma$, where $C_{6v}$ requires equal rates, is of the same size and measures the grid, and a grid part can add to or cancel a physical part at M. The fits of the loss matrix at $9.43^\circ$ and $7.34^\circ$, where the levels determine the eigenvectors and the grid enters through $g_\Delta$, give $d=0.055$ and $-0.013$, which motivates the small values of $d$ that we examined at $5.09^\circ$. A change of 15\% in $R$ corresponds to a change of 15\% in $t/\gamma$, which shifts the angle by $0.09^\circ$--$0.16^\circ$ on the line through $6.01^\circ$ and $5.09^\circ$. The nearest-neighbor form leaves out longer-ranged terms and a third mode near the pair.

\section{Propagation calculations}\label{app:fullwave}
\subsection*{Full-wave calculation with a Wannier function}
We built $w_0$ in real space from the fields of the uniform structure on the $12\times12$ mesh at $32/a$ and the gauge of the construction from SCDM. At each grid point $\bm r$ of the moir\'e cell, $w_j(\bm r+\bm R)=N_k^{-1}\sum_{\bm k}e^{i\bm k\cdot(\bm r+\bm R)}\sum_m U_{mj}(\bm k)u_{m\bm k}(\bm r)$ is an inverse discrete Fourier transform over the mesh, and the function is periodic with a supercell of $12\times12$ moir\'e cells. A global phase makes the function real, with an imaginary part below $4\times10^{-4}$ of the real part. We set the function to zero beyond $5L_{\rm M}$ from its center, where $|w_0|^2$ has decreased by twelve orders of magnitude, and this cut removes the periodic images of the supercell. The Meep cell has 320 centers with periodic boundaries, and Sec.~S5 of the Supplemental Material~\cite{SM} gives the cell, the grid, the sampling, and the run time.

The ideal initial field is a combination of the Bloch modes of the pair, and the field after the cutoff and the interpolation onto the grid approximates it with a correlation of 0.9988 (Sec.~S5 of the Supplemental Material~\cite{SM}). We recorded the energy on each center as the period average of $H_z^2$ in a disk of radius $L_{\rm M}/2$, which contains 95\% of $|w_0|^2$. The periodic cell of about $16L_{\rm M}$ limits $R$ above $t/\gamma\approx4$ equally in the full wave and in the model.

Two conductivities of the dielectric give $\gamma=1.7\times10^{-4}$ and $8.6\times10^{-4}$ from the decay of the total energy, and $t=1.00\times10^{-3}$ from the hopping blocks gives $t/\gamma=5.8$ and 1.2. With the larger conductivity a static field remains on the excited center and its neighbors, and we exclude the times after the total energy falls below $3\times10^{-3}$ from the fit and from the time integral. The model uses the hopping blocks to the nearest neighbors in the gauge of $w_0$ on the same torus of 320 centers. The disks also contain the tails of the Wannier functions centered on the neighbors, 3.7\% of the energy at $\tau=0$, and we spread the populations of the model over the disks with the distribution of $w_0$ at $\tau=0$, neglecting the cross terms between centers.

\subsection*{Spread of the ordered lattice}
We derive $R=C_R(t/\gamma)L_{\rm M}$ for the nearest-neighbor model with a loss that is equal at every center. With the Bloch Hamiltonian $H(\bm k)$ in frequency and an initial orbital $\psi_0$ at one center, $\psi(\bm k,\tau)=e^{-2\pi iH(\bm k)\tau}\psi_0$, and the second moment of the intensity is the mean of $|\nabla_{\bm k}\psi|^2$ over the Brillouin zone. For $\tau\ll1/2\pi t$ this mean is $(2\pi\tau)^2\langle|\nabla_{\bm k}H\psi_0|^2\rangle=12\pi^2(t_\sigma^2+t_\pi^2)L_{\rm M}^2\tau^2$ for either $p$ orbital, with $t_\sigma$ and $t_\pi$ in frequency. For long times only the band velocities remain, and the mean over the two orbitals is $(2\pi\tau)^2\langle\frac12\sum_n|\nabla_{\bm k}E_n|^2\rangle$ with the two bands $E_n(\bm k)$ in frequency. The loss weights the time with $e^{-4\pi\gamma\tau}$, and $\int_0^\infty\tau^2e^{-4\pi\gamma\tau}d\tau/\int_0^\infty e^{-4\pi\gamma\tau}d\tau=1/8\pi^2\gamma^2$. Hence $C_R=\sqrt{3/2}\sqrt{t_\sigma^2+t_\pi^2}/t$ for $t\ll\gamma$, and $C_R=\langle\frac14\sum_n|\nabla_{\bm k}E_n|^2\rangle^{1/2}/(tL_{\rm M})$ for $t\gg\gamma$. For $t_\pi=0$ the two limits are 1.22 and 1.02, and for $t_\pi/t_\sigma=0.074$ of the uniform structure at $9.43^\circ$ they are 1.14 and 0.98. The numerical values of $R/L_{\rm M}$ divided by $t/\gamma$ for $t_\pi=0$ are 1.22 at $t/\gamma=0.1$, 1.13 at 1, and 1.02 at 10.

\begin{table*}
\caption{Response of the on-site energy to the radius of each hole. The second column is the scaled response of the uniform structure at $9.43^\circ$ from the shifted-boundary perturbation, with the gradients extrapolated from $0.06a$ and $0.12a$. The ranges are those of three choices of the gradients ($0.06a$ and $0.12a$ or $0.06a$ and $0.09a$ extrapolated, and $0.06a$ without extrapolation). The other columns are from finite differences of the levels in MPB alone, in the uniform structure at $9.43^\circ$ with all 73 holes, and at $7.34^\circ$ and in the silicon slab at $9.43^\circ$ with one hole of each group of equivalent holes. Levels is the derivative for a common change of all radii, from the levels at $r=0.2374a$ and $0.2474a$ in the uniform structure at $9.43^\circ$ (22.1 from the Wannier functions) and as in Table~\ref{tab:tol} and Sec.~S6 of the Supplemental Material in the other two. The effective number of holes is $(\sum_\alpha s_\alpha)^2/\sum_\alpha s_\alpha^2$, with $s_\alpha$ the response of $E_0$ to hole $\alpha$. The splitting is the root-mean-square half difference of the two eigenvalues of the on-site block in the second column, and half of the splitting of the doublet at $\Gamma$ in the others. The bond disorder is the root-mean-square change of an element of a hopping block. Both are relative to the root-mean-square shift of $E_0$ for errors independent from hole to hole.}
\label{tab:holes}
\begin{ruledtabular}
\begin{tabular}{lcccc}
 & Scaled response & \multicolumn{3}{c}{Finite differences} \\
Quantity & Uniform $9.43^\circ$ & Uniform $9.43^\circ$ & Uniform $7.34^\circ$ & Silicon slab $9.43^\circ$ \\
\hline
$dE_0/d(r/a)$, sum over holes & 22.4 (22.4--22.5) & 22.3 & 21.4 & 19.8 \\
$dE_0/d(r/a)$, levels & 22.2 & 22.2 & 21.4 & 19.5 \\
Effective number of holes & 15.2 (15.1--15.4) & 14.8 & 15.9 & 8.6 \\
Share of the hole at the center & 22\% & 22\% & 21\% & 31\% \\
Splitting / shift of $E_0$ & 0.46 (0.43--0.46) & 0.48 & 0.48 & 0.39 \\
Bond disorder / shift of $E_0$ & 0.026 (0.022--0.026) & -- & -- & -- \\
\end{tabular}
\end{ruledtabular}
\end{table*}

\subsection*{Propagation with disorder}
For errors independent from hole to hole, every hole of the lattice of moir\'e cells with periodic boundaries has a Gaussian error $\delta r_\alpha$ with the standard deviation $\sigma_r$, and $\sum_\alpha G^{(\alpha)}\delta r_\alpha$ (Appendix~\ref{app:holes}) gives the on-site blocks of all centers and the hopping blocks of all nearest-neighbor bonds. One hole changes the blocks of all centers and bonds within the range of its response, and the errors of neighboring blocks are correlated as in the crystal. We also used two simpler models, one in which every block has an independent Gaussian error with the same covariance and one with the shift of $E_0$ alone. At $t/\gamma=10$ the errors of the holes, the independent blocks, and the shift of $E_0$ alone halve $R$ at $\sigma_r=3.0$, 3.2, and $3.4\delta r_{\rm max}$, and at $t/\gamma=30$ the values are 1.6, 1.7, and $1.8\delta r_{\rm max}$. The two simpler models thus give values up to 13\% larger, and the tolerance for independent errors is 3.3 and 3.5 times that for a common change at $t/\gamma=10$ and 30. In units of $\delta r_{\rm max}$ the radius errors that halve $R$ are 0.5--0.9 for errors correlated around each center and 1.6--3.0 for independent errors. The values of $\sigma_r$ that halve $R$ are from lattices of $281\times281$ centers, with statistical errors of 1\%--3\% from the 16 realizations. On a lattice of $141\times141$ centers $R$ of the ordered lattice is limited by the size at $t/\gamma=30$ and converged to 0.3\% at $t/\gamma=10$ (Sec.~S6 of the Supplemental Material~\cite{SM}).

\section{Response of the Wannier Hamiltonian to each hole}\label{app:holes}
The derivative of the on-site energy for a common change of all radii follows from calculations at $r=0.2374a$ and $0.2474a$. In the uniform structure we calculated the Wannier functions at the resolution $32/a$ on the $6\times6$ mesh, and $f/|df_0/dr|$ is $0.43a$ at $9.43^\circ$ and $7.34^\circ$ (Sec.~S6 of the Supplemental Material~\cite{SM}). In the silicon slab we calculated the levels at $\Gamma$ and M with MPB, from which the nearest-neighbor model gives $E_0$ (Table~\ref{tab:tol}), and the derivative of $t_\sigma+t_\pi$ with respect to $r/a$ is $-0.12$ at $9.43^\circ$ and $-0.03$ at $7.34^\circ$ in units of $E$.

We write the first-order change of the matrix elements between the Wannier functions as $\delta h_{ij}(\bm R)=\sum_\alpha G^{(\alpha)}_{ij}(\bm R)\,\delta r_\alpha$. Here $\delta r_\alpha$ is the change of the radius of hole $\alpha$, $h_{ij}(\bm R)$ is the matrix element between $w_i$ at the origin and $w_j$ at $\bm R$, with $\bm R=0$ and the three nearest neighbors, and $G^{(\alpha)}_{ij}(\bm R)=\partial h_{ij}(\bm R)/\partial r_\alpha$ is in units of $E=(\omega a/c)^2$ per unit $r/a$. The operator of the 2D TE problem is $\Theta=-\nabla\cdot\varepsilon^{-1}\nabla$ acting on $H_z$, with the eigenvalue $E$. We used the Wannier functions of the uniform structure at $9.43^\circ$ from SCDM on the $12\times12$ mesh at $32/a$, each made real by a global phase and normalized as $\int|w_j|^2dA=1$. These real functions are the $p$ orbitals along and across $\bm L_1$ to within $1^\circ$.

When the boundary of hole $\alpha$ moves outward by $\delta r$, dielectric becomes air, and the perturbation theory of shifted boundaries gives~\cite{Johnson2002}
\begin{equation}
\begin{split}
G^{(\alpha)}_{ij}(\bm R)=\oint_\alpha\bigl[&\Delta(\varepsilon^{-1})\,\partial_tw_i\,\partial_tw_{j\bm R}\\
&-\Delta\varepsilon\,(\varepsilon^{-1}\partial_nw_i)(\varepsilon^{-1}\partial_nw_{j\bm R})\bigr]dl,
\end{split}
\label{eq:boundary}
\end{equation}
where $\Delta$ denotes the value in air minus that in the dielectric, and $\partial_t$ and $\partial_n$ are the derivatives along and normal to the boundary. The two factors $\partial_tH_z$ and $\varepsilon^{-1}\partial_nH_z$ are continuous across the boundary, and we evaluate them on the dielectric side. Holes of the two lattices overlap near the centers, and the integral runs only over the parts of each circle outside all other holes. At each center a hole of each lattice sits at the same point, and the two circles form one hole. MPB smooths the dielectric over about one pixel at a boundary, and the gradients depend on where they are taken. Section~S6 of the Supplemental Material~\cite{SM} gives the number of holes and the choices of the gradients.

We scaled Eq.~(\ref{eq:boundary}) to finite differences in MPB, because the sum over all holes from Eq.~(\ref{eq:boundary}) exceeds the derivative for a common change of all radii. For each of the 73 holes of the moir\'e cell we changed the radius of that hole in every cell by $\pm0.01a$ and calculated the pair at $\Gamma$, the three M points, and K. The sum of the two levels at each wave vector is the trace of $\delta h(\bm k)$, independent of how the orbitals mix, and the 73 finite differences add up to the derivatives of the levels for a common change of all radii to within 1\% at $\Gamma$, M, and K. Equation~(\ref{eq:boundary}) overestimates the sum of these traces by 17\%--26\%, depending on the choice of the gradients, with root-mean-square deviations of the 73 holes of 9\%--22\% of their root-mean-square value. We therefore scaled the response of each hole and of its images by the least-squares ratio of the finite-difference traces to those of Eq.~(\ref{eq:boundary}) at the five wave vectors. The factors lie between 0.68 and 1.03. The scaling keeps the shape of the response from Eq.~(\ref{eq:boundary}), namely the anisotropy of the on-site block and the division between the on-site and hopping blocks. The splittings at $\Gamma$ and K, which test this shape independently, agree with the finite differences to within 3\% for the extrapolated gradients and to within 10\% for $0.06a$ alone (Sec.~S6 of the Supplemental Material~\cite{SM}). Table~\ref{tab:holes} lists the scaled response, with the ranges over the three choices of the gradients, and Sec.~S6 lists the unscaled response. The effective number of holes is 16 in the uniform structure at $7.34^\circ$, and the hole at the center carries 31\% of the response in the silicon slab at $9.43^\circ$. For independent errors the shift of $E_0$ is thus about 3.9 times smaller in the uniform structure and 2.9 times smaller in the slab than for a common change around the center. The same errors split the two orbitals by 0.4--0.5 of the shift, and they change the hoppings by about 3\% of the shift of $E_0$. In the scaled response 51 holes within $0.43L_{\rm M}$ of the center carry 90\% of the response of $E_0$, and the hole at the center carries 22\%.

The finite differences also give the on-site response without Wannier functions. They give 14.8 for the effective number of holes and 0.48 for the ratio of the splitting to the shift, close to the scaled response. With one hole of each of the six groups of equivalent holes the results change little with $\delta r$ from $0.005a$ to $0.02a$. With one hole of each group we also calculated the uniform structure at $7.34^\circ$, which has 121 holes in 11 groups, and the silicon slab at $9.43^\circ$. In the slab the pair mixes with a dispersive band at K for the smaller radius of the hole at the center, and dropping the trace at K changes the effective number of holes from 8.6 to 8.7.

For the silicon slab at $9.43^\circ$ the on-site blocks of the centers are independent Gaussian errors with the effective number of holes of 8.6 and the ratio of the splitting to the shift of 0.39 from the finite differences. We neglected the correlations between the blocks and took the bond disorder relative to the shift of $E_0$ from the uniform structure, 0.026. With the bond disorder of 0 or 0.052 the values of $\sigma_r$ that halve $R$ change by less than 2\%. Independent errors halve $R$ at $2.5\delta r_{\rm max}$ for $t/\gamma=10$ and at $1.4\delta r_{\rm max}$ for 30, and a common change at $0.95\delta r_{\rm max}$ and $0.52\delta r_{\rm max}$.

\bibliography{refs}

\clearpage
\onecolumngrid
\begin{center}
\textbf{\large Supplemental Material for ``Quality factor needed for coupled-cavity lattices in merged moir\'e photonic crystals''}
\end{center}
\setcounter{table}{0}
\setcounter{figure}{0}
\setcounter{subsection}{0}
\renewcommand{\thetable}{S\arabic{table}}
\renewcommand{\thefigure}{S\arabic{figure}}
\renewcommand{\thesubsection}{\Alph{subsection}}
\section*{S1. Records of the predictions}

We recorded each prediction of the main text in a note of the project and committed the note to a version-controlled repository (git) before the results of the calculation that tests it. The commit records the content and the time. The repository is not public, and the times are not verified independently of the authors. Table~\ref{tab:s1} lists the commits with the times in Japan Standard Time. The table also lists the time of the first job file of the calculation on the computing system. This time is that of the file, and the repository does not fix it. For five of the six predictions the record precedes the job file, by 10~s to 13~min. For $t/\gamma$ at $5.09^\circ$ the job file precedes the record by 11~s (Sec.~S1~D), and every result of the calculation came after the record. The repository, with the notes, the scripts, and the job files, is available from the authors on request. Below we list for each prediction what the record fixed, what we changed after the calculation, and every quantity that the record predicted, including those that missed.

\begin{table*}[h]
\small
\caption{Records of the predictions. Angles is the number of twist angles in the line of the prediction, the record is the commit of the note with the prediction, and the calculation is the time of the first job file of the calculation that tests it on the computing system. $t_\sigma$ is in units of $E=(\omega a/c)^2$, and $t/\gamma$ is the ratio of the hopping to the radiative decay rate in the silicon slab. The difference is that of the calculation from the prediction.}
\label{tab:s1}
\begin{ruledtabular}
\begin{tabular}{lccccccc}
Quantity & $\theta$ & Angles & Record & Calculation & Predicted & Calculated & Difference \\
\hline
$t_\sigma$ & $5.09^\circ$ & 3 & eb7a7cf, 2026-11-05 12:27 & 2026-11-05 12:28 & $1.383\times10^{-3}$ & $1.357\times10^{-3}$ & $-1.9\%$ \\
$v_{\rm g}/c$ at K & $5.09^\circ$ & 3 & 345966c, 2026-11-09 16:53 & 2026-11-09 16:54 & $4.81\times10^{-3}$ & $4.78\times10^{-3}$ & $-0.6\%$\footnotemark[1] \\
$t_\sigma$ & $4.41^\circ$ & 4 & 1506be4, 2026-11-22 07:50 & 2026-11-22 07:51 & $5.12\times10^{-4}$ & $5.05\times10^{-4}$ & $-1.4\%$\footnotemark[2] \\
$v_{\rm g}/c$ at K & $4.41^\circ$ & 4 & 1506be4, 2026-11-22 07:50 & 2026-11-22 07:52 & $2.07\times10^{-3}$ & $1.93\times10^{-3}$ & $-7\%$ \\
$t/\gamma$ & $5.09^\circ$ & 3 & fb22a95, 8f964cf, 2026-11-22 11:18 & 2026-11-22 11:18\footnotemark[3] & 0.69--1.22 & 1.07 & inside \\
$t_\sigma$ & $3.89^\circ$ & 5 & 549ea52, 2026-11-22 11:51 & 2026-11-22 12:04 & $1.90\times10^{-4}$ & $1.883\times10^{-4}$ & $-0.9\%$ \\
\end{tabular}
\end{ruledtabular}
\footnotetext[1]{With the fit of the cone corrected after the calculation (Sec.~S1~B). The fit recorded with the prediction gives a value about 18\% lower.}
\footnotetext[2]{With the resolution and the choice of the subspace changed after the first calculation (Sec.~S1~C). The first calculation gave $+5.6\%$.}
\footnotetext[3]{11~s before the record (Sec.~S1~D).}
\end{table*}

\subsection{Hopping at $5.09^\circ$}
The record fixed the structure, the transverse-electric (TE) modes of a structure uniform along $z$ with $\varepsilon=6.25$ and $r=0.2424a$, and the three angles $9.43^\circ$, $7.34^\circ$, and $6.01^\circ$ of the fit, all at the resolution $32/a$. The line of $\ln t_\sigma$ in $L_{\rm M}$ through these angles, with the slope $-0.563/a$, gave $t_\sigma=1.38\times10^{-3}$, and the record stated that a calculated value between $1.3\times10^{-3}$ and $1.5\times10^{-3}$ would support the law. The record also predicted the on-site energy $E_0=4.50$--4.52 and the frequency $f=0.3384$ of the pair from lines in $1/L_{\rm M}^2$, and the width of the pair, 0.008--0.010 in $E$.

At $32/a$ the grid split the doublet at $\Gamma$ by $2\times10^{-4}$ in $\omega a/2\pi c$, larger than the hopping, and we therefore calculated the Wannier functions at $48/a$, where the splitting is $1.4\times10^{-5}$. The resolution of the calculation thus differs from that of the three points of the fit. The Wannier functions from the selected columns of the density matrix (SCDM) and from the transport gauge give the same hopping matrices, with $t_\sigma=(1.354$--$1.361)\times10^{-3}$ on the six bonds and the mean $1.357\times10^{-3}$, inside the stated range. The note of the calculation lists $1.347\times10^{-3}$ for the transport gauge, a value taken from the real parts of the hopping matrices alone, and the eigenvalues of the complex matrices agree with SCDM to all digits. The width of the pair, 0.0085 in $E$, lies inside the prediction. The on-site energy 4.473 and the frequency 0.3365--0.3368 lie outside the predictions by 0.7\% and 0.4\%, and after the calculation we attributed these misses to the lines in $1/L_{\rm M}^2$, which are empirical. The record converted the width to frequency as $2\times10^{-4}$, a mistake of the conversion, and the correct value is $(3.0$--$3.8)\times10^{-4}$.

\subsection{Group velocity at K at $5.09^\circ$}
The record fixed the formula $v_{\rm g}/c=(3\sqrt3/8)(t_\sigma-t_\pi)L_{\rm M}/E_{\rm K}^{1/2}$ with $E_{\rm K}=E_0-\tfrac32(t_\sigma+t_\pi)$, $t_\sigma$ from the exponential law, $t_\pi=0$, and $E_0$ extrapolated linearly in $L_{\rm M}$, and it gave $v_{\rm g}/c=4.81\times10^{-3}$. The record also fixed the calculation, the bands of MIT Photonic-Bands (MPB) at K and at $\bm q=0.02$ and $0.04|\bm K|$ from K at $48/a$, fitted as at $6.01^\circ$. That fit assumed the splitting $s^2=s_0^2+(2v_{\rm g}q)^2$, where $s_0$ is the splitting at K by the grid, and it gave a value about 18\% below the prediction. The grid shifts the Dirac point away from K, and the splitting then follows $s=2v_{\rm g}|\bm q-\bm q_0|$. After the calculation we corrected the fit to include the shift $\bm q_0$ at all four angles. The recorded fit lies below the corrected fit by 2.5\% at $9.43^\circ$, 0.1\% at $7.34^\circ$, 2.9\% at $6.01^\circ$, and 18\% at $5.09^\circ$, where the corrected fit gives $4.78\times10^{-3}$, 0.6\% below the prediction. With the corrected fit the bands of MPB agree with the Slater--Koster model of the Wannier functions to within 0.4\% at the four angles. The group velocity follows from the hopping through the model, and it does not test the law independently.

\subsection{Hopping and group velocity at $4.41^\circ$}
The record fixed the structure and the line through the four angles from $9.43^\circ$ to $5.09^\circ$, with the slope $-0.5661/a$, and gave $t_\sigma=5.12\times10^{-4}$ and $v_{\rm g}/c=2.07\times10^{-3}$. The record did not fix the method of the calculation. The first calculation, at $48/a$ on the $6\times6$ mesh with the two modes of the smallest area fraction, gave $t_\sigma=5.41\times10^{-4}$, $+5.6\%$ from the prediction. At this resolution the grid split the doublets at $\Gamma$ and K by $1.0\times10^{-4}$ in $\omega a/2\pi c$, as much as the predicted width of the pair, and we calculated the levels at $\Gamma$ and K at $56/a$, $64/a$, and $72/a$. The levels give $t_\sigma+t_\pi=(4.86$--$4.89)\times10^{-4}$ at the four resolutions. At $64/a$ the splitting is $8\times10^{-6}$, and we calculated the $6\times6$ mesh at this resolution. The selection by the area fraction picked a mode mixed with a dispersive band at 12 wave vectors, and we used the disentanglement of the four modes nearest to the pair instead. This gives $t_\sigma=5.05\times10^{-4}$, $-1.4\%$ from the prediction, and the $3\times3$ sub-mesh gives the same value. The bands of MPB near K at $64/a$ give $v_{\rm g}/c=1.93\times10^{-3}$, 7\% below the prediction, where the splitting of the cone at $0.04|\bm K|$ is comparable to the splitting by the grid, and the Wannier model gives $2.075\times10^{-3}$.

\subsection{Ratio of the hopping to the radiative decay rate at $5.09^\circ$}
The record fixed the silicon slab of the main text, the line of $\ln(t/\gamma)$ in $L_{\rm M}$ through $9.43^\circ$, $7.34^\circ$, and $6.01^\circ$, and the calculation in Meep at $29.105/a$ with an air layer of $3a$ and a record length of 8000, with $t$ from the summed levels at $\Gamma$ and M and $\gamma$ from the mean $Q$ of the four modes. The first commit, at 11:18:45, gave $t/\gamma=0.68$--1.29, and a commit 8~s later replaced it with 0.69--1.22 after recomputing the fit. The job file on the computing system is dated 11:18:34, and the calculation ended at 16:35. The record thus precedes every result of the calculation but follows the job file by 11~s. The calculation at $29.105/a$ gives $t/\gamma=1.07$ with the recorded mean $Q$, inside the recorded range. With the mean decay rate of the four modes the value is 1.05. The record did not fix the window of the fit of the fields. These values are from the times 600--3600, before the numerical instability, with six growing poles removed. Our first fits up to 4800 with four poles removed gave 1.07--1.19 with the mean $Q$ and 1.05--1.19 with the mean decay rate for the orders 10, 14, and 20 of the extraction of the modes. At $34.4/a$, a resolution that the record did not fix, the two means give 1.13 and 1.02.

\subsection{Hopping at $3.89^\circ$}
The record fixed the line through the five angles from $9.43^\circ$ to $4.41^\circ$, with the slope $-0.5678/a$, which gave $t_\sigma=1.90\times10^{-4}$, and it fixed the method in advance: resolution $64/a$, the $3\times3$ mesh, the disentanglement of the four modes nearest to the pair, and, as a second estimate, the two modes of the smallest area fraction. It also fixed a rule for the resolution: if the grid splits the doublets at $\Gamma$ and K by more than a third of the predicted width of the pair, $6t$, the calculation is repeated at another resolution. At $64/a$ the disentanglement gave $t_\sigma=1.888\times10^{-4}$, while the doublets were split by $6\times10^{-5}$, above the threshold of $1.4\times10^{-5}$. Following the rule we repeated the calculation at $80/a$, where the splitting is $4\times10^{-6}$. The disentanglement gives $t_\sigma=1.883\times10^{-4}$, $-0.9\%$ from the prediction, and the second estimate gives $1.900\times10^{-4}$. The levels at $\Gamma$ and K give $t_\sigma+t_\pi=1.866\times10^{-4}$, and $t_\sigma=1.90\times10^{-4}$ with $t_\pi=-3\times10^{-6}$ from the disentanglement.

\section*{S2. Splitting of the doublets by the grid}

The degeneracy at $\Gamma$ follows from the sixfold symmetry, and the splitting measures the discretization error (Table~\ref{tab:res}). At $4.41^\circ$ the splitting does not decrease monotonically with the resolution, while $(E_\Gamma-E_{\rm K})/4.5$ of the mean levels stays constant to 0.6\%.

\begin{table*}[h!]
\caption{Splitting of the doublets by the discretization in the uniform structure, in $\omega a/2\pi c$, at $\Gamma$ at $5.09^\circ$ and at $\Gamma$ and K at $4.41^\circ$ and $3.89^\circ$, and the hopping from the mean levels at $\Gamma$ and K, in $(\omega a/c)^2$.}
\label{tab:res}
\begin{ruledtabular}
\begin{tabular}{cccc}
$\theta$ & Resolution & Splitting $(10^{-5})$ & $(E_\Gamma-E_{\rm K})/4.5\ (10^{-4})$ \\
\hline
$5.09^\circ$ & $32/a$ & 20 & -- \\
 & $48/a$ & 1.4 & -- \\
$4.41^\circ$ & $48/a$ & 10--11 & 4.86 \\
 & $56/a$ & 3.1 & 4.88 \\
 & $64/a$ & 0.8 & 4.87 \\
 & $72/a$ & 1.6 & 4.89 \\
$3.89^\circ$ & $64/a$ & 6 & -- \\
 & $80/a$ & 0.4 & 1.87 \\
\end{tabular}
\end{ruledtabular}
\end{table*}

\section*{S3. Levels and bandwidths of the slabs}

We solve for the bands in blocks of 24 with the pair inside one block, because a block boundary near the pair changed $(E_\Gamma-E_{\rm K})/4.5$ by 1.3\% at $9.43^\circ$.

\begin{figure*}[h!]
\includegraphics[width=\textwidth]{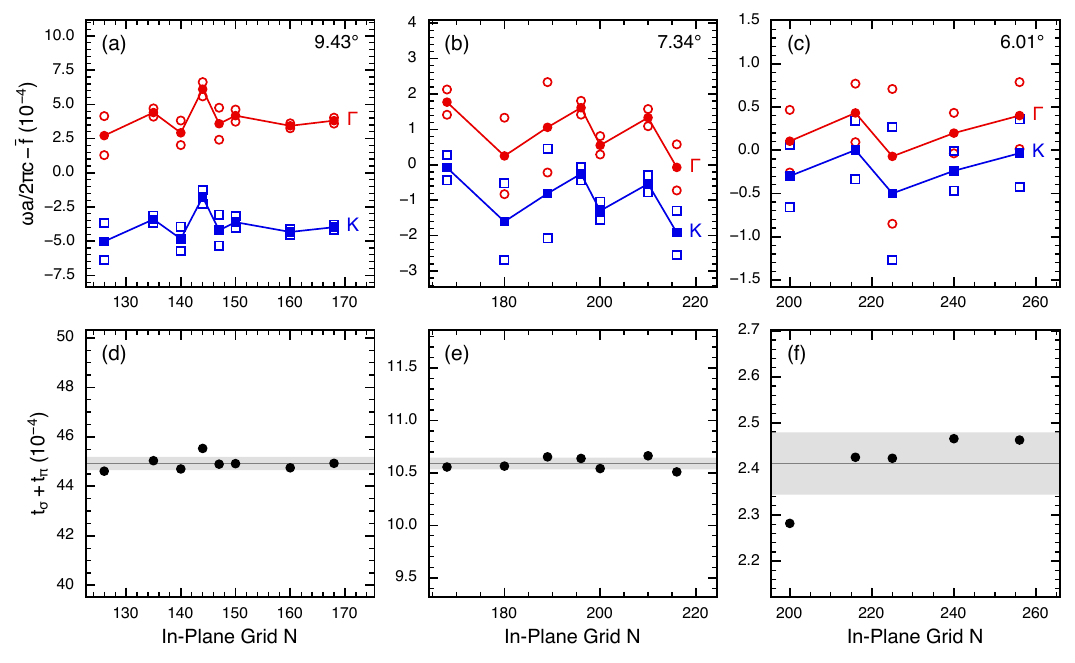}
\caption{Doublets of the pair in the silicon slab at $\Gamma$ and K as functions of the in-plane grid of $N_{\rm in}\times N_{\rm in}$ points, at $9.43^\circ$, $7.34^\circ$, and $6.01^\circ$. (a)--(c) Frequencies of the two levels of each doublet (open symbols) and their mean (filled symbols), relative to the mean $\bar f$ of the four levels over the grids. Circles show $\Gamma$ and squares show K. (d)--(f) $t_\sigma+t_\pi=(E_\Gamma-E_{\rm K})/4.5$ from the mean levels, with the mean (line) and the standard deviation (band) of Table~\ref{tab:slab} of the main text. The vertical range is $\pm12\%$ of the mean, the systematic uncertainty from the height of the supercell.}
\label{fig:levels}
\end{figure*}

Figure~\ref{fig:levels} shows the doublets of the silicon slab and the hopping from their mean levels on all the in-plane grids. The splitting varies irregularly with the grid, from $4\times10^{-5}$ to $2.9\times10^{-4}$ in $\omega a/2\pi c$, and the mean levels at $\Gamma$ and K shift together. The splitting is equal at $\Gamma$ and K within $1.5\times10^{-5}$, $5\times10^{-6}$, and $2\times10^{-6}$ at $9.43^\circ$, $7.34^\circ$, and $6.01^\circ$. At $6.01^\circ$ the fraction of the field of the pair inside the cylinder is 0.986 at $\Gamma$ and 0.983 at K.

For the dependence on the height of the supercell (Table~\ref{tab:height} of the main text) we used in-plane grids of $147\times147$, $180\times180$, and $216\times216$ points at the three angles. In the cases we use, the doublets lie within $6\times10^{-5}$ of their positions at the height of $4a$, and their splitting is equal at $\Gamma$ and K within 10\%. In the two excluded cases the doublet at $\Gamma$ keeps its position and splitting at $4a$, and only the doublet at K mixes with the air layer. A resolution of $32/a$ along $z$ changes the value by 0.7\% at $9.43^\circ$.

The level difference includes more distant hoppings. At $9.43^\circ$ on the grid of the Wannier calculation it gives $4.47\times10^{-3}$. The nearest neighbors give $4.35\times10^{-3}$, and shells beyond $\sqrt{3}L_{\rm M}$ give the remaining $1.2\times10^{-4}$. The hoppings of these shells stay at $(2$--$5)\times10^{-5}$ from $2L_{\rm M}$ to $2\sqrt{3}L_{\rm M}$ independently of the distance, and we regard them as a numerical floor. A serial calculation on this grid, with a block boundary near the pair, gives a floor 2--3 times higher.

Table~\ref{tab:levels} lists the levels of the pair at $\Gamma$, M, and K in the slabs of indium gallium arsenide phosphide (InGaAsP) and gallium nitride (GaN) with the holes and thicknesses of the experiments. For the structure of Ref.~\onlinecite{Luan2023} at $9.43^\circ$, with $r=0.185a$ and a thickness of $0.4a$, the calculation gives a wavelength of 1604~nm at $\Gamma$ for $a=500$~nm, as in their design. Table~\ref{tab:luan} lists the bandwidths read from Fig.~S4 of the supplementary information of Ref.~\onlinecite{Luan2023}, digitized at 400 dots per inch with the logarithmic axis calibrated on seven decades. The angles read from the figure lie $0.05^\circ$--$0.06^\circ$ above the commensurate angles $(m,m+1)$, and we assign them to these angles.

\begin{table*}[h!]
\caption{Levels of the pair in the slabs of the experiments with MPB, in $\omega a/2\pi c$, at the supercell height $H$ and the resolution given. $A$ is the range of the area fraction of the pair, $t=(\Sigma_\Gamma-\Sigma_{\rm M})/8$ is $t_\sigma+t_\pi$ in frequency, and $\delta_{\rm K}$ is the mean level at K minus the value $f_0-1.5t$ of the nearest-neighbor model, in units of $t$.}
\label{tab:levels}
\begin{ruledtabular}
\begin{tabular}{lcccccccc}
Slab & $\theta$ & $H$, resolution & $\Gamma$ & M & K & $A$ & $t\ (10^{-5})$ & $\delta_{\rm K}/t$ \\
\hline
InGaAsP & $9.43^\circ$ & $4a$, $24/a$ & 0.342373, 0.342457 & 0.341242, 0.342121 & 0.341560, 0.341637 & 0.08 & 18.3 & $+0.05$ \\
 & $9.43^\circ$ & $5a$, $32/a$ & 0.341915, 0.341968 & 0.340777, 0.341585 & 0.341074, 0.341125 & 0.08 & 19.0 & $+0.07$ \\
 & $7.34^\circ$ & $4a$, $20/a$ & 0.338671, 0.338697 & 0.338421, 0.338590 & 0.338463, 0.338491 & 0.056 & 4.46 & $-0.14$ \\
 & $6.01^\circ$ & $4a$, $20/a$ & 0.335680, 0.335801 & 0.335660, 0.335738 & 0.335632, 0.335755 & 0.04 & 1.04 & $-0.03$ \\
GaN & $9.43^\circ$ & $5a$, $24/a$ & 0.377603, 0.377800 & -- & 0.374744, 0.374935 & 0.12--0.14 & -- & -- \\
 & $7.34^\circ$ & $5a$, $24/a$ & 0.371887, 0.372099 & 0.370598, 0.371015 & 0.370777, 0.370982 & 0.08--0.12 & 29.7 & $+0.75$ \\
 & $6.01^\circ$ & $5a$, $20/a$ & 0.368030, 0.368196 & 0.367779, 0.367983 & 0.367781, 0.367937 & 0.06--0.08 & 5.80 & $+0.12$ \\
Ref.~\onlinecite{Luan2023} & $9.43^\circ$ & $4a$, $24/a$ & 0.311724, 0.311745 & 0.307441, 0.309976 & 0.308371, 0.308390 & 0.12--0.16 & 75.7 & $+0.07$ \\
\end{tabular}
\end{ruledtabular}
\end{table*}

\begin{table*}[h!]
\caption{Bandwidths $W$ of the flat band read from Fig.~S4 of the supplementary information of Ref.~\onlinecite{Luan2023} (InGaAsP, $a=500$~nm, $r=0.185a$, thickness 200~nm), in wavelength, at the commensurate angles $(m,n)$. $Q_{\rm min}=\lambda/2t$ with $\lambda=1600$~nm and $t$ between $W/6$ and $W/4.5$. The residual is that of $\ln W$ from the line $\ln W\propto-L_{\rm M}/1.84a$.}
\label{tab:luan}
\begin{ruledtabular}
\begin{tabular}{cccccc}
$(m,n)$ & $\theta$ & $L_{\rm M}/a$ & $W$ (nm) & $Q_{\rm min}$ & Residual \\
\hline
$(3,4)$ & $9.43^\circ$ & 6.08 & 18.5 & 190--260 & $-0.05$ \\
$(4,5)$ & $7.34^\circ$ & 7.81 & 7.63 & 470--630 & $-0.00$ \\
$(5,6)$ & $6.01^\circ$ & 9.54 & 2.96 & 1200--1600 & $-0.01$ \\
$(6,7)$ & $5.09^\circ$ & 11.27 & 1.22 & 3000--3900 & $+0.04$ \\
$(8,9)$ & $3.89^\circ$ & 14.73 & 0.189 & $(1.9$--$2.5)\times10^4$ & $+0.06$ \\
$(10,11)$ & $3.15^\circ$ & 18.19 & $2.95\times10^{-2}$ & $(1.2$--$1.6)\times10^5$ & $+0.08$ \\
$(13,14)$ & $2.45^\circ$ & 23.39 & $1.40\times10^{-3}$ & $(2.6$--$3.4)\times10^6$ & $-0.15$ \\
$(16,17)$ & $2.00^\circ$ & 28.58 & $1.01\times10^{-4}$ & $(3.6$--$4.7)\times10^7$ & $+0.05$ \\
\end{tabular}
\end{ruledtabular}
\end{table*}

\section*{S4. Modes and quality factors in Meep}

The quality factors of Table~\ref{tab:meep} of the main text are from fits with the method of estimation of signal parameters via rotational invariance techniques (ESPRIT)~\cite{Roy1989}. At $43.8/a$ we excited the modes at $\Gamma$ and M in separate calculations, with sources of equal and opposite sign at two centers one moir\'e period apart. At resolution $42/a$ the fit gives three modes near the pair with frequencies that coincide at $\Gamma$ and M, and the four modes cannot be identified. Thus, we do not use this resolution. We removed the numerical instability at $7.34^\circ$, $6.01^\circ$, and $5.09^\circ$ before the fit with a finite-impulse-response filter whose zeros are the growing poles found by ESPRIT late in the record. The values at $7.34^\circ$ are then unchanged. At $6.01^\circ$ and $29/a$, doubling the air layer from $3a$ to $6a$ changes the mean $Q$ by 1\%.

With an absorber of thickness $4a$ in place of the perfectly matched layer, the fields at $6.01^\circ$ and $29/a$ show no growing poles up to the record length of 12000, and the fit gives the same frequencies and $Q$ to five digits for record lengths from 60\% of the record to the whole record and for orders from 8 to 20. At $35/a$ the fields do not grow either, the fit is stable to the same accuracy, and the mean $Q$ is $7.1\times10^4$. At $5.09^\circ$ and $29.1/a$ the frequencies and $Q$ agree to within 0.1\% for these record lengths and orders. With the perfectly matched layer at $5.09^\circ$ we removed six growing poles and fitted the times from 600 to 3600, where the frequencies and $Q$ agree to within 1\% for the orders 14 and 20. For ends of the fit between 2400 and 4800 the frequencies and $Q$ agree to within 1.5\% for order 20. The fit up to 4800 of Appendix~\ref{app:slab} of the main text removes four poles, and the ranges of $t/\gamma$ are for the orders 10, 14, and 20. At $5.09^\circ$ and $29.1/a$ the fits of the sums of the two decay rates at K, the midpoint of $\Gamma$K, $(\tfrac14,0)$, and $(\tfrac14,\tfrac12)$ are of the same kind as those at $\Gamma$ and M, and the records at these points grow from about 2000 on. At some of the wave vectors of Table~\ref{tab:qk} the fit at $6.01^\circ$ also finds a third mode of small amplitude near the pair.

Table~\ref{tab:qk} lists the pair at eight wave vectors at $9.43^\circ$ and $7.34^\circ$ at the resolutions of Table~\ref{tab:meep} of the main text. The cell of Meep is the rectangle spanned by $\bm L_1$ and $2\bm L_2-\bm L_1$, which holds two moir\'e cells, and a calculation with the moir\'e wave vector $\bm k$ as the Bloch wave vector of the rectangle gives the modes at $\bm k$ and at $\bm k+\bm b_1+\bm b_2/2$. The fields at two points separated by $\bm L_2$ differ by the phase $e^{i\bm k\cdot\bm L_2}$ for the first and by its negative for the second, and their sum and difference separate the two wave vectors. The values are from the first 60\% of the record, and orders from 8 to 20 and longer records give the same values to the digits given wherever the fit finds the two modes.

\begin{table*}[h!]
\caption{Modes of the pair in the silicon slab at eight wave vectors in Meep, at $26.96/a$ for $9.43^\circ$ and $28.68/a$ for $7.34^\circ$. Frequency in $\omega a/2\pi c$ with $Q/10^4$ in parentheses. The wave vector is given in units of $\bm b_1$ and $\bm b_2$, with $\bm b_1=(2\pi/L_{\rm M})(1,-1/\sqrt3)$ and $\bm b_2=(2\pi/L_{\rm M})(0,2/\sqrt3)$, and as a point on the lines between $\Gamma$, M, and K.}
\label{tab:qk}
\begin{ruledtabular}
\begin{tabular}{llcc}
Point & $\bm k$ & $9.43^\circ$ & $7.34^\circ$ \\
\hline
$\Gamma$ & (0, 0) & 0.327782 (2.75) & 0.323647 (3.80) \\
 &  & 0.328222 (2.45) & 0.324104 (3.37) \\
M & (0, $\tfrac12$) & 0.327157 (3.01) & 0.323567 (3.43) \\
 &  & 0.327498 (2.62) & 0.323858 (2.91) \\
K & ($\tfrac13$, $-\tfrac13$) & 0.327025 (2.70) & 0.323463 (3.58) \\
 &  & 0.327465 (2.46) & 0.323920 (3.19) \\
$\tfrac12$ of $\Gamma$K & ($\tfrac13$, $\tfrac16$) & 0.327158 (2.97) & 0.323501 (3.67) \\
 &  & 0.327987 (2.36) & 0.324044 (3.37) \\
$\tfrac12$ of $\Gamma$M & ($\tfrac14$, 0) & 0.327327 (2.95) & 0.323550 (3.69) \\
 &  & 0.327985 (2.61) & 0.324036 (3.33) \\
$\tfrac34$ of $\Gamma$K & ($\tfrac14$, $\tfrac12$) & 0.327082 (2.56) & 0.323490 (3.59) \\
 &  & 0.327572 (2.39) & 0.323934 (3.14) \\
$\tfrac12$ of MK & ($\tfrac{5}{12}$, $-\tfrac16$) & 0.326912 (2.47) & 0.323452 (3.54) \\
 &  & 0.327664 (2.24) & 0.323950 (3.19) \\
-- & ($\tfrac{5}{12}$, $\tfrac13$) & 0.326913 (2.82) & 0.323441 (3.62) \\
 &  & 0.327903 (2.02) & 0.324023 (3.24) \\
\end{tabular}
\end{ruledtabular}
\end{table*}

Table~\ref{tab:meepexp} lists the modes of the InGaAsP and GaN slabs. For the InGaAsP slab at $9.43^\circ$, the mean $Q$ decreases from $1.96\times10^4$ at $26.96/a$ to $1.81\times10^4$ at $31.89/a$, and the difference of the summed levels at $\Gamma$ and M is $1.472\times10^{-3}$ at both resolutions. The values agree to five digits over the lengths of the record and the orders of the fit. For the GaN slab at $6.01^\circ$ the difference of the summed levels gives $t_\sigma+t_\pi=6.2\times10^{-5}$, 7\% above the value of MPB.

\begin{table*}[h!]
\caption{Modes of the InGaAsP and GaN slabs at $\Gamma$ and M in Meep, frequency in $\omega a/2\pi c$ with $Q$ in parentheses. For the GaN slab at $9.43^\circ$ the frequencies of the two modes near the pair at M are not given.}
\label{tab:meepexp}
\begin{ruledtabular}
\begin{tabular}{lcccc}
Slab & $\theta$ & Resolution & $\Gamma$ & M \\
\hline
InGaAsP & $9.43^\circ$ & $26.96/a$ & 0.341140 ($1.73\times10^4$) & 0.340215 ($2.39\times10^4$) \\
 & & & 0.341352 ($1.67\times10^4$) & 0.340805 ($2.05\times10^4$) \\
 & $7.34^\circ$ & $28.68/a$ & 0.337095 ($3.46\times10^4$) & 0.337010 ($3.07\times10^4$) \\
 & & & 0.337560 ($3.17\times10^4$) & 0.337283 ($2.84\times10^4$) \\
GaN & $9.43^\circ$ & $26.96/a$ & 0.377251 ($2.70\times10^4$) & -- (564) \\
 & & & 0.377573 ($2.45\times10^4$) & -- (2343) \\
 & $7.34^\circ$ & $28.68/a$ & 0.371435 ($3.80\times10^4$) & 0.370294 ($2.59\times10^4$) \\
 & & & 0.371732 ($3.87\times10^4$) & 0.370507 ($1.72\times10^3$) \\
 & $6.01^\circ$ & $28.93/a$ & 0.367431 ($3.53\times10^4$) & 0.367299 ($3.61\times10^4$) \\
 & & & 0.367931 ($2.94\times10^4$) & 0.367565 ($1.75\times10^4$) \\
InGaAsP & $6.01^\circ$ & $28.93/a$ & 0.334126 ($3.69\times10^4$) & 0.334108 ($4.95\times10^4$) \\
 & & & 0.334692 ($3.19\times10^4$) & 0.334624 ($4.08\times10^4$) \\
\end{tabular}
\end{ruledtabular}
\end{table*}

\section*{S5. Full-wave calculation}

The Wannier function $w_0$ and the cell are those of Appendix~\ref{app:fullwave} of the main text. At the resolution $36.82/a$ a rectangle of two moir\'e cells holds $224\times388$ pixels, and every center lies on a pixel. We interpolated $w_0$ bilinearly onto the pixels, and the field in Meep after the initialization correlates with $w_0$ to 0.9988. The cell consists of $16\times10$ rectangles of two moir\'e cells, $97a\times105a$ with 320 centers. The calculation uses the Courant factor 0.5 and runs to $\tau c/a=1500$, about nine times $1/2\pi t$ with $t$ in frequency. We recorded $H_z^2$ every $0.36a/c$, an eighth of the period, and averaged eight samples.

The conductivities $\sigma_D=2.8\times10^{-3}$ and $1.4\times10^{-2}$ give the decay rates $\gamma=1.7\times10^{-4}$ and $8.6\times10^{-4}$ of the main text. The static field that remains on the excited center and its neighbors with the larger conductivity has $1.4\times10^{-4}$ of the initial energy.

\section*{S6. Response to each hole and disorder}

We checked Eq.~(\ref{eq:boundary}) of the main text with the finite differences of Appendix~\ref{app:holes}. The moir\'e cell holds 73 holes, and we included the 1675 holes within $2.5L_{\rm M}$ of the center. We took the gradients at $0.06a$ and $0.12a$ from the boundary in the dielectric and extrapolated them linearly to the boundary, and as alternatives we extrapolated from $0.06a$ and $0.09a$ or used $0.06a$ alone. The change of the radius of one hole in every cell gives the response summed over the hole and its periodic images. At $\Gamma$ and K the pair forms a doublet, and the perturbation splits it by the difference $v$ of the two eigenvalues of $\delta h(\bm k)$. The grid already splits the doublets, by $8\times10^{-4}$ in $E$ at $\Gamma$, and to first order the splitting at $\pm\delta r$ is $|s_0\bm n_0\pm\delta r\,\bm v|$, where $s_0$ is the splitting of the unperturbed structure and $\bm n_0$ its direction in the space of the traceless $2\times2$ matrices. The combination $(s_+^2+s_-^2-2s_0^2)/2\delta r^2=v^2$ thus gives $v$ independent of $\bm n_0$. The scaling of the main text uses only the traces, and the splittings at $\Gamma$ and K test the anisotropy of the on-site block and the hopping blocks independently.

For the on-site response without Wannier functions, the traces of each hole at the five wave vectors follow $\mathrm{Tr}A_0+2\sum_{\bm R}\mathrm{Tr}A_{\bm R}\cos(\bm k\cdot\bm R)$ with the on-site block $A_0$ and the hopping blocks $A_{\bm R}$ of the three bonds, and a least-squares fit gives the on-site shift. Holes at equal distance from the center have equal responses by the $C_{6v}$ symmetry, and the 73 holes form six such groups at $9.43^\circ$. With one hole of each group and $\delta r=0.005a$, $0.01a$, and $0.02a$, the sum over the holes is 22.31, 22.33, and 22.36, the effective number of holes 14.9, 14.9, and 15.0, and the ratio of the splitting to the shift 0.48, 0.47, and 0.47. The uniform structure at $7.34^\circ$ and the silicon slab at $9.43^\circ$ are calculated with one hole of each group, the slab with $\delta r=0.02a$ and the resolution $24/a$ in MPB (Table~\ref{tab:holes} of the main text). With $\delta r=0.01a$ for the hole at the center and for the group at the distance $a$ in the slab, the sum over the holes changes from 19.8 to 20.1, and the effective number of holes and the ratio of the splitting to the shift stay at 8.6 and 0.39.

Table~\ref{tab:unscaled} compares the response before and after the scaling. Before the scaling the sum over the holes is 14\%--25\% larger than the derivative of $E_0$ from the levels.

\begin{table*}[h!]
\caption{Response of the on-site energy to the radius of each hole in the uniform structure at $9.43^\circ$ from the shifted-boundary perturbation, before and after the scaling. The gradients are extrapolated from $0.06a$ and $0.12a$, and the ranges are those of three choices of the gradients ($0.06a$ and $0.12a$ or $0.06a$ and $0.09a$ extrapolated, and $0.06a$ without extrapolation). The quantities are those of Table~\ref{tab:holes} of the main text.}
\label{tab:unscaled}
\begin{ruledtabular}
\begin{tabular}{lcc}
Quantity & Unscaled & Scaled \\
\hline
$dE_0/d(r/a)$, sum over holes & 27.7 (25.3--27.7) & 22.4 (22.4--22.5) \\
$dE_0/d(r/a)$, levels & 22.2 & 22.2 \\
Effective number of holes & 15.9 (15.6--18.7) & 15.2 (15.1--15.4) \\
Share of the hole at the center & -- & 22\% \\
Splitting / shift of $E_0$ & 0.48 & 0.46 (0.43--0.46) \\
Bond disorder / shift of $E_0$ & 0.026 (0.025--0.026) & 0.026 (0.022--0.026) \\
\end{tabular}
\end{ruledtabular}
\end{table*}

Table~\ref{tab:tolu} lists the derivatives with respect to the hole radius in the uniform structure.

\begin{table*}[h!]
\caption{Derivatives with respect to the hole radius in the uniform structure, as in Table~\ref{tab:tol} of the main text. $t$ is $t_\sigma$ in units of $E$.}
\label{tab:tolu}
\begin{ruledtabular}
\begin{tabular}{cccccc}
$\theta$ & $dE_0/d(r/a)$ & $dt/d(r/a)$ & $f/|df_0/dr|$ & $Q_{\rm min}$ & $\delta r_{\rm max}$ \\
\hline
$9.43^\circ$ & 22.1 & $-0.12$ & $0.43a$ & 174 & $1.2\times10^{-3}a$ \\
$7.34^\circ$ & 21.4 & $-0.16$ & $0.43a$ & 466 & $4.7\times10^{-4}a$ \\
\end{tabular}
\end{ruledtabular}
\end{table*}

In the simulation of the disorder the sums over the holes are correlations on the lattice, and we evaluated them with fast Fourier transforms. The simulation uses the Hamiltonian in units of $t_\sigma$, the time $\tau'=2\pi t_\sigma\tau$, and the rate $\gamma'=\gamma/t_\sigma$, where $t_\sigma$ and $\gamma$ are in frequency, so that the weight $e^{-2\gamma'\tau'}$ equals $e^{-4\pi\gamma\tau}$ of the main text. The time evolution uses the fourth-order Runge--Kutta method with a step chosen from the spectral width of the Hamiltonian and at most $0.05/\gamma'$. The factor $e^{-2\gamma'\tau'}$ is integrated exactly over each step with the intensity linear in the step, up to the time after which the second moment receives less than $10^{-4}$ of the total. The norm changes by less than $10^{-6}$ in the absence of loss, and for a lattice of $9\times9$ centers $R$ agrees with the exact diagonalization to within $4\times10^{-4}$. On a lattice of $141\times141$ centers the ordered lattice gives $R=24.9L_{\rm M}$ at $t/\gamma=30$, and $28.7L_{\rm M}$ on $281\times281$ centers. At $t/\gamma=10$ the two sizes give 9.82 and $9.85L_{\rm M}$.

\end{document}